# Ultrafast X-ray tracking of terahertz-driven phonon-polaritons

N. Kida[1,2,*], T. Togashi[1,2], and Y. Ikemoto[1]

[1] *Japan Synchrotron Radiation Research Institute (JASRI), 1-1-1 Kouto, Sayo-cho, Hyogo 679-5198, Japan*

[2] *RIKEN SPring-8 Center, 1-1-1 Kouto, Sayo-cho, Hyogo 679-5148, Japan*

*n-kida@spring8.or.jp

Resonant driving of collective modes with strong terahertz electric fields offers a route to ultrafast control of material properties. Yet how the underlying microscopic lattice dynamics govern macroscopic functional responses remains poorly understood. Here we resolve terahertz-driven structural dynamics in the prototypical ferroelectric $LiNbO_3$ by subcycle X-ray diffraction using 10-fs hard X-ray free-electron laser pulses. We observe a transient lattice deformation along the polar axis, yielding an effective converse piezoelectric coefficient of approximately 1 pm/V, together with a coherent phonon-polariton oscillation at 1.7 THz with a decay time of 1.6 ps. Complementary near-infrared and ultraviolet transmission measurements reveal effective electro-optic coefficients exceeding their static counterparts by more than an order of magnitude, suggesting a substantial contribution from the teraherz-driven phonon-polariton. By combining X-ray diffraction and ultrafast second-harmonic generation measurements, we further quantify the effective electrostriction coefficient, revealing a marked departure from static polarization-lattice coupling. Our findings establish a quantitative connection between microscopic collective lattice dynamics and macroscopic functional responses in ferroelectrics, highlighting the role of phonon-polaritons in ultrafast material control.

Resonant excitation of low-energy collective modes by strong terahertz or mid-infrared pulses has emerged as a powerful approach to ultrafast control of structural, electronic, and magnetic properties in solids with minimal photocarrier generation and associated heating [1-3]. One of the key features of this approach is the ability to exploit interactions between collective modes, including nonlinear phonon-phonon [4], magnon-phonon [5, 6], magnon-magnon [7, 8], and phonon-polariton coupling [9]. Such interactions, together with the hybrid nature of collective modes, offer new opportunities to access unconventional lattice dynamics, including the coherent excitation of magnon-polarons [10] and chiral phonon-polaritons [11], as well as nonlinear excitation of Raman-active phonons through sum-frequency [12] and parametric processes [13]. Direct microscopic insight into terahertz-driven collective lattice dynamics has been gained through time-resolved diffraction and scattering experiments, revealing soft-modes [4, 14, 15], polar-acoustic collective modes [16], interlayer shear phonon modes [17], and emergent collective modes of topological polar textures [18-21]. Of particular interest is the ability of strong-field driving of such collective modes to induce pronounced changes in macroscopic material properties and even to generate new functionalities inaccessible under equilibrium conditions, including ferroelectricity [22, 23], magnetization [24-26], topological symmetry changes [17, 27], and chirality [28]. Despite these advances, how microscopic lattice dynamics associated with these excitations are quantitatively coupled to macroscopic functional responses remains poorly understood.

To address this issue, we focus on the prototypical ferroelectric $LiNbO_3$ (Fig. 1a), which provides an attractive platform for establishing such a microscopic-to-macroscopic connection because its spontaneous polarization and electro-optic properties are intrinsically coupled to lattice degrees of freedom. Owing to the polar nature of $LiNbO_3$, infrared-active optical phonons couple to electromagnetic fields to form phonon-polaritons [29], which govern its dielectric response at terahertz frequencies. Strong terahertz and mid-infrared excitation has enabled the exploration of anharmonic lattice potentials [30, 31], the identification of nonlinear coupling between phonon-polariton modes [32], and the transient reversal of ferroelectric polarization through anharmonic mode coupling [9, 33]. Phonon-polaritons have also been shown to greatly enhance the second-order nonlinear susceptibility at terahertz frequencies [34]. Beyond electric and nonlinear optical functionalities, recent studies on $LiNbO_3$ have suggested the existence of chiral phonons [35] and demonstrated the emergence of large magneto-optical responses through the excitation of chiral phonon-polaritons [11]. These findings highlight the rich functionalities mediated by phonon-polaritons in $LiNbO_3$.

Here, by combining ultrafast time-resolved X-ray diffraction using 10-fs hard X-ray free-electron laser (XFEL) pulses with second-harmonic generation (SHG) and two-color near-infrared/ultraviolet transmission measurements, we directly resolve both terahertz-driven transient structural deformation and coherent phonon-polariton dynamics with subcycle temporal resolution. By correlating these structural dynamics with the accompanying modulation of polarization and optical properties, we determine effective electrostriction and electro-optic coefficients that substantially exceed their static values. These enhancements suggest an important role of resonantly driven phonon-polaritons in the ultrafast modulation of macroscopic material properties.

## X-ray tracking of terahertz-driven structural deformations

We first investigated the terahertz-driven ferroelectric structural deformation in $z$-cut $LiNbO_3$ using ultrafast time-resolved X-ray diffraction (Fig. 1b). Figure 2a shows the rocking curve of the (0012) Bragg reflection (circles) measured in the absence of a terahertz electric field, obtained by integrating the region of interest (ROI) on the two-dimensional detector (Fig. 1c). Here, the rotation angle of the sample $\varphi$ is defined as the angle between the *a*-axis and the incident X-ray wavevector (Fig. 1b). The solid line represents a fit to the data using a pseudo-Voigt function, $I = \eta L(\varphi, \Gamma) + (1 - \eta)G(\varphi, \Gamma)$, where Lorentzian $L(\varphi, \Gamma)$ and Gaussian $G(\varphi, \Gamma)$ components, respectively, and $\eta$ is their relative contribution. The fit reproduces the experimental data well with a peak position $\varphi_0 = 31.3724°$, a linewidth parameter $\Gamma = 0.007°$, and $\eta = 0.5$. In addition, several weak satellite peaks are discernible around the main Bragg reflection, likely associated with periodically domain-inverted (PDI) gratings in $LiNbO_3$ [36].

Figure 2b shows the rocking curve measured under a positive terahertz electric field $E_{\mathrm{THz}} = +0.14$ MV/cm (red circles). Relative to the zero-field peak position ($\varphi_0$ is indicated by the vertical dashed line), the Bragg peak shifts towards higher $\varphi$. The red line represents a fit using the pseudo-Voigt function. Under a negative terahertz electric field $E_{\mathrm{THz}} = -0.14$ MV/cm, the peak shifts towards lower $\varphi$ (blue circles and line). The inset of Fig. 2b reveals a linear shift in the Bragg peak position with $E_{\mathrm{THz}}$ (black line). To further characterize this field-induced shift, we extracted the field-odd response defined as $I_{\mathrm{Odd}} = I(+E_{\mathrm{THz}}) - I(-E_{\mathrm{THz}})$ (Fig. 2c). The $I_{\mathrm{Odd}}$ is negative on the lower-angle side of the Bragg peak and positive on the higher-angle side, crossing zero close to the zero-field peak position (vertical dashed line). The sharp features superimposed on this response are attributed to the PDI-related satellite peaks, as they are confined to the angular region containing these peaks. The observed $I_{\mathrm{Odd}}$ can be described by a small shift of the rocking curve, $I_{\mathrm{Odd}} = -2\Delta\varphi_0 \frac{dI}{d\varphi}$. As shown by the green line in Fig. 2c, this expression reproduces the experimental data well with $\Delta\varphi_0 = 5 \times 10^{-4}$. The corresponding relative change in the *c*-axis lattice constant is estimated from Bragg’s law using $\Delta c/c = -\cot\varphi\Delta\varphi_0$, yielding a lattice strain on the order of $\sim 10^{-5}$.

In ferroelectrics, electric-field-induced lattice deformation can be described by the converse piezoelectric effect, expressed as $\Delta c/c = d_{33}E_{\mathrm{THz}}$, where $d_{33}$ is the converse piezoelectric coefficient along the *c*-axis. From the experimentally determined $\Delta c/c$, we obtain an effective $d_{33}$ of approximately 1 pm/V. This value is smaller than the reported static values of approximately 6 pm/V [37] and 16 pm/V [38], but the observed linear field dependence is consistent with a converse piezoelectric response.

To reveal the three-dimensional character of the structural deformation, we performed reciprocal-space mapping under $+E_{\mathrm{THz}}$ and $-E_{\mathrm{THz}}$ (Methods). Figures 2d-2f show the projections of $I_{\mathrm{Odd}}$ onto the $Q_x - Q_z$, $Q_y - Q_z$, and $Q_x - Q_y$ planes, respectively. Here, $x$, $y$, and $z$ correspond to the *a*-, *b*-, and *c*-axes, respectively. The intensity distributions under $+E_{\mathrm{THz}}$ and $-E_{\mathrm{THz}}$ are superimposed as red and blue contours, respectively. The paired positive and negative intensity features reveal field-polarity-dependent displacements of the Bragg peak; the longitudinal displacement along $Q_z$ reflects expansion and contraction of the *c*-axis lattice constant ($Q_x - Q_z$ in Fig. 2d), whereas transverse displacements along $Q_x$ and $Q_y$ ($Q_y - Q_z$ in Fig. 2e and $Q_x - Q_y$ in Fig. 2f) reveal an accompanying lattice tilt of approximately 0.0016° (Supplementary Note 1). Thus, the field-odd structural response comprises both lattice strain and lattice reorientation. The coexistence of these responses can be related to the oblique incidence of the *p*-polarized terahertz electric field (Fig. 1b), which has components both parallel and perpendicular to the *c*-axis. However, the observed transverse displacement is not confined to the direction of the in-plane terahertz electric field, suggesting a more complex anisotropic lattice response. We also identify a field-even response, characterized by an increase in the Bragg peak intensity and a reduction in its linewidth, together with changes in the transverse reciprocal-space intensity distribution (Supplementary Note 2 and Supplementary Fig. S1).

## Ultrafast X-ray tracking of terahertz-driven phonon-polaritons

We next investigated the temporal evolution of the terahertz-driven lattice response. Figure 3a shows the pump-probe delay dependence of the relative X-ray diffraction intensity change $\Delta I/I_0$ at $\varphi = 31.373°$. The intensity was normalized by the average intensity $I_0$ measured before the arrival of the terahertz pulse. The green line represents the temporal terahertz-electric-field waveform $E_{\mathrm{THz}}(t)$, measured at the sample position (Methods), with a peak field magnitude ~0.42 MV/cm. Immediately after terahertz excitation, $\Delta I/I_0$ exhibits an initial decrease, followed by an increase and a subsequent decrease within approximately 1 ps. This transient response is followed by oscillations persisting for several picoseconds. The initial negative and positive changes closely follow the incident $E_{\mathrm{THz}}(t)$. However, the intensity variation observed near 0.5 ps cannot be reproduced by a field-odd contribution alone. As demonstrated by the rocking-curve measurements (Supplementary Notes 1 and 2 and Supplementary Fig. S1a), the diffraction intensity contains both field-odd and field-even contributions. We therefore consider an instantaneous response consisting of a component proportional to $E_{\mathrm{THz}}(t)$ and another proportional to $E_{\mathrm{THz}}^2(t)$ (orange line in Fig. 3a). After subtracting these instantaneous contributions from the experimental data, a pronounced oscillatory component remains (purple circles in Fig. 3a), which is described by a damped sinusoidal function with a frequency of 1.7 THz and a decay time of 1.6 ps (purple line). Figure 3b compares the fast Fourier intensity spectra of the residual experimental signal (purple circles) and the fitted oscillatory component (purple line). Both spectra exhibit a peak near 1.7 THz, confirming the characteristic frequency of the coherent oscillation. Based on these observations, we describe the temporal evolution of $\Delta I/I_0$ as the sum of $E_{\mathrm{THz}}(t)$, $E_{\mathrm{THz}}^2(t)$, and damped oscillatory contributions:

$$
\begin{aligned}
\frac{\Delta I}{I_0}(t) &= aE_{\mathrm{THz}}(t) + bE_{\mathrm{THz}}^2(t) \\
&\quad + A\exp\left(-\frac{t - t_{\mathrm{phase}}}{\tau}\right)\sin\left[\omega\left(t - t_{\mathrm{phase}}\right) + \vartheta\right]H(t - t_{\mathrm{on}}).
\end{aligned}
\tag{1}
$$

Here, $a$, $b$, and $A$ are amplitudes; $\omega$ is the angular frequency; $t_{\mathrm{on}}$ is the onset time of the oscillation; $t_{\mathrm{phase}}$ is the reference time defining the oscillation phase; $\vartheta$ is the phase offset; $\tau$ is the decay time; $H(t - t_{\mathrm{on}})$ is the Heaviside step function. The red line in Fig. 3a shows the fitted result, which reproduces the overall temporal evolution of the experimental data, from the initial rapid intensity modulation to the subsequent damped oscillations. The remaining discrepancies at longer delay times may arise from the re-excitation of the 1.7 THz oscillation by subsequent features in $E_{\mathrm{THz}}(t)$ (green line), an effect not included in the present model.

To further examine the field-polarity dependence of the 1.7 THz oscillation, we performed additional measurements with the polarity of the incident $E_{\mathrm{THz}}(t)$ reversed (Supplementary Note 3 and Supplementary Fig. S2). The observed temporal response could be reasonably reproduced by reversing the signs of both $E_{\mathrm{THz}}(t)$ and the 1.7 THz oscillatory component while keeping the $E_{\mathrm{THz}}^2(t)$ component unchanged. This field-odd character is consistent with the direct coupling of a coherent lattice mode to the terahertz electric field. Notably, the oscillation frequency of 1.7 THz nearly coincides with the spectral maximum of the incident terahertz pulse (Fig. 3c).

To identify the microscopic origin of this coherent lattice response, we consider the phonon-polariton dispersion in $LiNbO_3$. $LiNbO_3$ exhibits infrared-active optical phonons [29] that couple strongly to electromagnetic fields, forming phonon-polaritons [39, 40]. Previous studies have demonstrated coherent phonon-polariton excitation through impulsive stimulated Raman scattering (ISRS) using 800-nm pump pulses, with the detected frequencies and wavevectors governed by the excitation and probing geometries. Examples include oscillations at 1.3 THz, 2.4 THz, 3.4 THz, and 4.1 THz in $LiNbO_3$ detected by 800-nm probe [39] and at 1.5 THz in $LiTaO_3$ detected by X-ray probe [41]. In contrast, terahertz electric fields can drive phonon-polaritons directly through their infrared activity [30]. In our experimental geometry (Fig. 1b), the *p*-polarized terahertz electric field allows excitation of both $A_1$- and E-symmetry phonon modes. However, the (0012) reflection, with its scattering vector parallel to the $c^*$-axis, is selectively sensitive to $A_1$-symmetry lattice distortions to first order. Figure 3d shows the phonon-polariton dispersion (yellow circles) determined from the measured terahertz-to-far-infrared reflectivity spectrum (Supplementary Fig. S3) and the reported data (Supplementary Note 4), together with the spectrum of the imaginary part of the dielectric function $\varepsilon_2$ spectrum (pink line), revealing the $A_1$ phonon-polariton branches of $LiNbO_3$ [39, 40]. On the basis of this dispersion, the symmetry selectivity of the X-ray probe, and the field-odd character of the observed oscillation, we attribute the 1.7 THz oscillation to a coherently driven phonon-polariton involving an $A_1$-symmetry lattice vibration. This oscillatory component is comparative with the observed lattice response, corresponding to a *c*-axis lattice deformation with an amplitude of approximately 0.6 mÅ at 0.42 MV/cm (purple line in Fig. 2a).

An important question is how such finite-wavevector phonon-polaritons manifest themselves in X-ray diffraction. Previous terahertz pump–optical probe measurements of $LiNbO_3$ revealed a mode at 3.9 THz preferentially detected under the wavevector-selection conditions imposed by the optical probing geometry [30]. Unlike optical probing, where wavevector selection arises from optical birefringence, X-ray diffraction probes periodic lattice modulations through scattering at reciprocal-space positions displaced from a Bragg reflection by the phonon-polariton wavevector. At 1.7 THz, the phonon-polariton wavevector estimated from the dispersion relation is approximately $1.5 \times 10^3 \text{ cm}^{-1}$ (Supplementary Note 5). For our experimental geometry, the corresponding reciprocal-space displacement is smaller than the measured width of the (0012) Bragg peak. Consequently, scattering from the phonon-polariton may remain unresolved within the Bragg reflection and contribute to its time-dependent intensity.

This terahertz-driven coherent response contrasts with the slower structural dynamics reported in ferroelectric $BaTiO_3$ thin films [14], where resonant excitation of a soft optical phonon induced vibrational heating and subsequent lattice expansion on a timescale governed by acoustic propagation. In $LaAlO_3$ thin films, nonlinear coupling between driven infrared-active phonons and strain leads to lattice expansion quadratic in the driving electric field, accompanied by coherent acoustic oscillations [42]. In bulk $LiNbO_3$, here we instead observe a 1.7 THz coherent phonon-polariton oscillation superimposed on the prompt lattice response, without a comparable delayed lattice expansion. This contrast highlights the ability of strong terahertz electric fields to drive coherent lattice deformation on subcycle timescales through phonon-polariton excitation, distinct from the acoustic-mode-mediated strain dynamics in thin films. The substantial contribution of the coherent phonon-polariton to the observed lattice response raises the question of how this collective excitation manifests itself in macroscopic functional properties.

## Enhanced electro-optic response under terahertz excitation

To examine the connection between the terahertz-driven lattice dynamics and the macroscopic electro-optic response (Supplementary Note 6), we performed ultrafast time-resolved transmission measurements at 800 nm and 400 nm, both within the transparent spectral region of $LiNbO_3$ (Figs. 4a and 4d). At both probe wavelengths, the relative transmission change $\Delta T/T_0$ closely follows the applied $E_{\mathrm{THz}}(t)$ (Figs. 4b and 4e) and exhibits a linear field dependence (Figs. 4c and 4f). Furthermore, reversing the polarity of $E_{\mathrm{THz}}(t)$ reverses the temporal profile of $\Delta T/T_0$ at 800 nm (Supplementary Note 7 and Supplementary Fig. S4). The observed $\Delta T/T_0$ of −3% at 800 nm and −3.5% at 400 nm corresponds to relative refractive-index changes $\Delta n/n_0$ of approximately −4.05% and −4.34%, respectively (Supplementary Note 6).

The effective electro-optic coefficient depends on both the frequency of the applied terahertz electric field $\Omega_{\mathrm{THz}}$ and the optical probe wavelength $\lambda$, which is expressed as $r_{33}(\Omega_{\mathrm{THz}}, \lambda) = -\frac{2}{n(\lambda)^2 E_{\mathrm{THz}}(\Omega_{\mathrm{THz}})} \frac{\Delta n(\lambda)}{n_0(\lambda)}$. Using the experimentally determined refractive-index changes and the corresponding peak terahertz electric fields, we obtain effective electro-optic coefficients with magnitudes of approximately 374 pm/V and 483 pm/V at 800 nm and 400 nm, respectively. Remarkably, these values exceed by more than an order of magnitude those reported in the static and sub-terahertz frequency regimes (Supplementary Note 8 and Supplementary Fig. S5). Such large effective electro-optic coefficients suggest an additional contribution beyond the conventional nonresonant electro-optic response.

The coherent phonon-polariton directly observed by X-ray diffraction provides a possible microscopic origin for this enhanced electro-optic response [43]. The contribution of the phonon-polariton to the refractive-index modulation can be expressed as $\Delta n(\omega, \lambda) = \frac{\partial n(\lambda)}{\partial Q_{\mathrm{PP}}(\omega)} Q_{\mathrm{PP}}(\omega)$, where $Q_{\mathrm{PP}}$ is the lattice coordinate associated with the phonon-polariton. Within the framework of a driven damped harmonic oscillator, the lattice response is given by $Q_{\mathrm{PP}}(\omega) \propto \frac{E_{\mathrm{THz}}(\omega)}{\omega_{\mathrm{pp}}^2 - \omega^2 - i\gamma\omega}$, where $\omega_{\mathrm{pp}}$ and $\gamma$ are the resonance frequency and damping constant, respectively. Since the electro-optic coefficient is proportional to $\Delta n(\omega, \lambda)/E_{\mathrm{THz}}(\omega)$, the phonon-polariton contribution to the electro-optic coefficient exhibits a resonant enhancement: $r_{33}(\Omega_{\mathrm{THz}}, \lambda) \propto \frac{1}{\omega_{\mathrm{pp}}^2 - \Omega_{\mathrm{THz}}^2 - i\gamma\Omega_{\mathrm{THz}}}$. The spectral overlap between the incident terahertz pulse and the phonon-polariton resonance at 1.7 THz may therefore contribute to the large effective electro-optic coefficients observed here. Our findings thus suggest that the hybridization of optical phonons with terahertz electric fields plays an important role in enhancing macroscopic material responses.

## Quantifying polarization-lattice coupling under terahertz excitation

Beyond the electro-optic response, the combined structural and optical measurements allow us to quantitatively examine the coupling between polarization and lattice deformation under strong terahertz excitation. To this end, we performed ultrafast time-resolved SHG measurements using 800-nm probe pulses (Fig. 4g) (Supplementary Note 9). The relative SH intensity change $\Delta I_{\mathrm{SH}}/I_0$ closely follows the applied $E_{\mathrm{THz}}(t)$ (Fig. 4h), reaching approximately −3% at −0.3 MV/cm and exhibiting a linear field dependence (Fig. 4i). Using the relation $I_{\mathrm{SH}} \propto |P_{\mathrm{NL}}|^2$, the observed SHG modulation corresponds to a relative change in nonlinear optical polarization $\Delta P_{\mathrm{NL}}/P_0 = {}^{1}/_{2}\, \Delta I_{\mathrm{SH}}/I_0$ of approximately −1.5% (Supplementary Note 9).

In ferroelectrics, the strain is related to the polarization through electrostriction. For the strain along the *c*-axis, this relation is expressed as $S_3 = Q_{33}P_3^2$, where $Q_{33}$ is the electrostriction coefficient along the *c*-axis. Expanding this relation around the spontaneous polarization $P_{\mathrm{S}}$ gives $\Delta S_3 \sim 2Q_{33}P_{\mathrm{S}}\Delta P_3$ for $\Delta P_3 \ll P_{\mathrm{S}}$. Thus, the finite spontaneous polarization gives rise to a strain response linear in the terahertz-driven polarization change, consistent with the observed linear field dependence of the lattice deformation. Assuming that $\Delta P_{\mathrm{NL}}/P_0$ reflects the relative change in $P_3$, i.e., $\Delta P_3/P_{\mathrm{S}} \sim \Delta P_{\mathrm{NL}}/P_0$, we estimate the effective electrostriction coefficient using $Q_{33} = \frac{\Delta c}{c}\frac{1}{2P_{\mathrm{S}}\Delta P_3}$. Using $\Delta c/c$ determined by X-ray diffraction (Fig. 2c), $\Delta I_{\mathrm{SH}}/I_0$ determined by SHG (Fig. 4h), and $P_{\mathrm{S}} = 0.71\ \mathrm{C/m^2}$ [44], we obtain a magnitude of $Q_{33} = 2.03 \times 10^{-3}\ \mathrm{m^4/C^2}$, which is eight times smaller than the estimated static value $\sim 1.65 \times 10^{-2}\ \mathrm{m^4/C^2}$ (Supplementary Note 10). As in the case of the electro-optic response, this deviation suggests that the ultrafast polarization-lattice coupling cannot be fully described by its static counterpart. A departure from equilibrium polarization-lattice coupling has also been demonstrated in $BaTiO_3$, where above-bandgap excitation induces a transient decoupling of polarization and strain through photocarrier generation [45]. In the present case, the substantial coherent lattice response associated with phonon-polariton excitation may instead contribute to the modification of the effective electrostriction coefficient.

Taken together, our complementary X-ray diffraction and optical measurements establish a quantitative link between terahertz-driven microscopic lattice deformation and macroscopic functional responses, highlighting the importance of coherent phonon-polariton dynamics in ultrafast material control.

## Methods

## Materials

We used commercially available optically polished $LiNbO_3$ crystals. For linear optical, terahertz pump–SHG probe, and terahertz pump–two-color (near-infrared/ultraviolet) transmission probe measurements, we used the same *x*-cut single crystal with a size of 10 mm × 10 mm × 0.5 mm (thickness). For terahertz pump–X-ray diffraction probe measurements, we used a *z*-cut single crystal with a size of 10 mm × 10 mm × 0.5 mm (thickness). All measurements were performed at room temperature.

## Linear optical measurements

Polarized reflectivity spectra of $LiNbO_3$ in the terahertz-to-far-infrared region crystal were measured by a Fourier-transform spectrometer installed at the BL43IR beamline of SPring-8, Japan. The electric field of the incident light was set parallel to the *c*-axis (extraordinary axis). We used a liquid-He-cooled Si bolometer as a detector.

## Terahertz emission and detection setup

Strong terahertz pulses were generated by optical rectification in the nonlinear organic crystal, 4-*N,N*-dimethylamino-4’-*N*’-methylstilbazolium 2,4,6-trimethylbenzenesulfonate (DSTMS) [46]. To optimize terahertz emission, we used 1550-nm signal-output pulses from an optical parametric amplifier (OPA) pumped by a Ti:sapphire regenerative amplifier (central wavelength, 800 nm; pulse duration, 30 fs; repetition rate, 60 Hz) [47]. The OPA laser system was synchronized with the XFEL at SACLA, Japan, operating at a repetition rate of 30 Hz. The polarization of the OPA signal-output pulses was set parallel to the *a*-axis of DSTMS.

The generated terahertz pulses were collimated and focused onto the sample using three off-axis parabolic mirrors. The terahertz beam profile at the sample position was characterized using a terahertz camera equipped with an uncooled microbolometer array (Fig. 1d). The terahertz-electric-field waveform was measured by conventional electro-optic (EO) sampling using a 170-μm-thick GaP(110) crystal. The 800-nm probe pulses for EO sampling were supplied by the Ti:sapphire regenerative amplifier.

The fast Fourier intensity spectrum of the terahertz electric field exhibited a peak at approximately 1.7 THz, with spectral components extending up to approximately 4 THz (Fig. 3c). These spectral characteristics can be understood in terms of Pockels-effect-induced modulation of the phase-matching conditions within the DSTMS crystal, as discussed in detail in Ref. [47].

## Terahertz pump–X-ray diffraction probe setup

A *z*-cut $LiNbO_3$ single crystal was mounted on a four-axis Huber diffractometer. Hard X-ray pulses delivered at BL3 of SACLA (photon energy, 10 keV; pulse duration, 10 fs; repetition rate, 30 Hz) were focused onto the sample to a typical X-ray spot size of 39 μm (Fig. 1d). The X-ray and terahertz beams were spatially overlapped at the sample position, with the terahertz spot size (1.9 mm) being substantially larger than the X-ray spot size (Fig. 1d). The diffracted X-rays were recorded using a two-dimensional multiport charge-coupled device (MPCCD) detector (Fig. 1c) [48]. Diffraction images were acquired on a shot-by-shot basis, and the temporal evolution of the Bragg diffraction intensity was obtained by varying the pump-probe delay time. The relative arrival-time jitter between the near-infrared laser pulses and the XFEL pulses was monitored using a GaAs-based timing diagnostic tool employing an X-ray pump–800-nm probe scheme [49, 50]. The relative arrival time was determined for individual XFEL shots, with a timing uncertainty of approximately 20 fs.

## Terahertz pump–SHG probe setup

The terahertz-driven modulation of second-harmonic (SH) intensity was investigated using near-infrared probe pulses from the same Ti:sapphire regenerative amplifier (central wavelength, 800 nm; pulse duration, 30 fs; repetition rate, 60 Hz). An $x$-cut $LiNbO_3$ single crystal was used for the SHG measurements. The polarization of the 800-nm probe pulses was aligned parallel to the $c$-axis. Unless otherwise stated, the incident terahertz electric field was also polarized parallel to the $c$-axis. The generated SH light at 400 nm was detected using a Si photodetector in transmission geometry. A band-pass filter was placed before the detector to suppress the transmitted fundamental light at 800 nm. We confirmed that the SH intensity scaled quadratically with the incident 800-nm probe intensity, as shown in Supplementary Fig. S6.

## Terahertz pump–near-infrared/ultraviolet transmission probe setups

The terahertz-driven transmission changes were measured using 800-nm near-infrared pulses from the Ti:sapphire regenerative amplifier and their second-harmonic pulses at 400 nm generated in a $\beta$-$BaB_2O_4$ (BBO) crystal. We used the same $x$-cut $LiNbO_3$ single crystal as in the SHG measurements. Both the probe electric field and the incident terahertz electric field were polarized parallel to the $c$-axis. The transmitted probe light was detected using a Si photodetector with an appropriate band-pass filter for each probe wavelength.

## Reciprocal-space mapping from MPCCD image

The two-dimensional diffraction images recorded using the MPCCD detector were converted into reciprocal-space coordinates to determine the scattering vector $\mathbf{Q} = (Q_x, Q_y, Q_z)$ corresponding to each detector pixel. The X-ray photon energy was 10 keV, corresponding to a wavelength of $\lambda$ = 1.23984 Å. The MPCCD pixel size $p$ was 50 μm and the sample-to-detector distance $L$ was 0.82 m. A reference pixel $(x_0, y_0)$ was defined on the detector, and the displacement of each pixel $(x, y)$ from the reference position was calculated as $\Delta X = (x - x_0)p$ and $\Delta Y = (y - y_0)p$. Let $\mathbf{e}_x$ and $\mathbf{e}_y$ denote two orthogonal unit vectors in the detector plane and $\mathbf{n}_0$ the unit vector along the reference scattering direction. Assuming that the detector plane is perpendicular to $\mathbf{n}_0$, and that the reference pixel corresponds to the intersection of this direction with the detector plane, the vector from the sample to each pixel is given by $\mathbf{r}_f = L\mathbf{n}_0 + \Delta X\mathbf{e}_x + \Delta Y\mathbf{e}_y$. The unit vector along the scattered X-ray direction is then calculated as $\mathbf{n}_f = \frac{\mathbf{r}_f}{|\mathbf{r}_f|}$. For elastic X-ray scattering, the incident and scattered wavevectors have the same magnitude, $k = 2\pi/\lambda$. Thus, the scattered wavevector is expressed as $\mathbf{k}_f = k\mathbf{n}_f$. The scattering vector in the laboratory coordinate system is then obtained as $\mathbf{Q}_{\mathrm{lab}} = \mathbf{k}_f - \mathbf{k}_i$, where $\mathbf{k}_i$ is the incident wavevector.

To reconstruct the three-dimensional reciprocal-space intensity distribution from the rocking-curve measurements, the scattering vector was transformed from the laboratory coordinate system into the sample-fixed coordinate system using the sample rotation angle recorded for each diffraction image. Defining $R(\varphi)$ as the rotation matrix that transforms vectors from the sample-fixed coordinate system into the laboratory coordinate system, the scattering vector in the sample-fixed coordinate system is given by $\mathbf{Q}_{\mathrm{sample}} = R^{-1}(\varphi)\mathbf{Q}_{\mathrm{lab}}$. In the present study, $Q_z$ was defined along the reciprocal $c^*$ axis of $LiNbO_3$, $Q_x$ perpendicular to $Q_z$ within the scattering plane, and $Q_y$ normal to the scattering plane. Accordingly, the reciprocal-lattice vector corresponding to the ideal (0012) Bragg reflection is expressed as $\mathbf{G}_{(0012)} = \left(0,0,G_{(0012)}\right)$. The diffraction intensities of all MPCCD pixels acquired at different rocking angles were mapped onto a common three-dimensional reciprocal-space grid according to their calculated scattering vectors, yielding the three-dimensional intensity distribution around the (0012) Bragg reflection.

**Acknowledgements:** We thank M. Yabashi for continuous support and all the staff of SACLA, especially, Y. Aso, Y. Harui, H. Higashino, K. Horikawa, H. Inoue, M. Kawano, T. Kin, T. Koshimae, S. Kurihara, T. Murakami, M. Nakatani, K. Oi, H. Okazaki, and K. Yabumoto for their experimental supports at SACLA. We also thank T. Osaka and Y. Tokunaga for fruitful discussion. The experiments at SACLA were performed by the approval of the Japan Synchrotron Radiation Research Institute (JASRI) (Proposal No. 2023B8014, 2024B8055, 2025A8074, 2025B8010, 2025B8086) and the experiments at SPring-8 were performed by the approval of JASRI (Proposal No. 2024B1955, 2025A1138).

**Funding:** This work was partly supported by JSPS KAKENHI, Grants No. 23H01463 (to N. K.), No. 23K26157 (to N. K.), and No. 23K03271 (to Y. I.).

**Author contributions:** N. K. performed the overall experiments at SACLA with a support of T. T. N. K. and Y. I performed reflectivity experiments at SPring-8. N. K. constructed terahertz pump–X-ray/SHG/optical-probe setup, conceived the study, interpreted the results, and wrote the manuscript with inputs from all other authors.

**Competing interests:** The authors declare no competing interests.

**Additional information:**

**Supplementary information** The online version contains supplementary material available at

**Correspondence and requests for materials should be addressed to N. Kida**

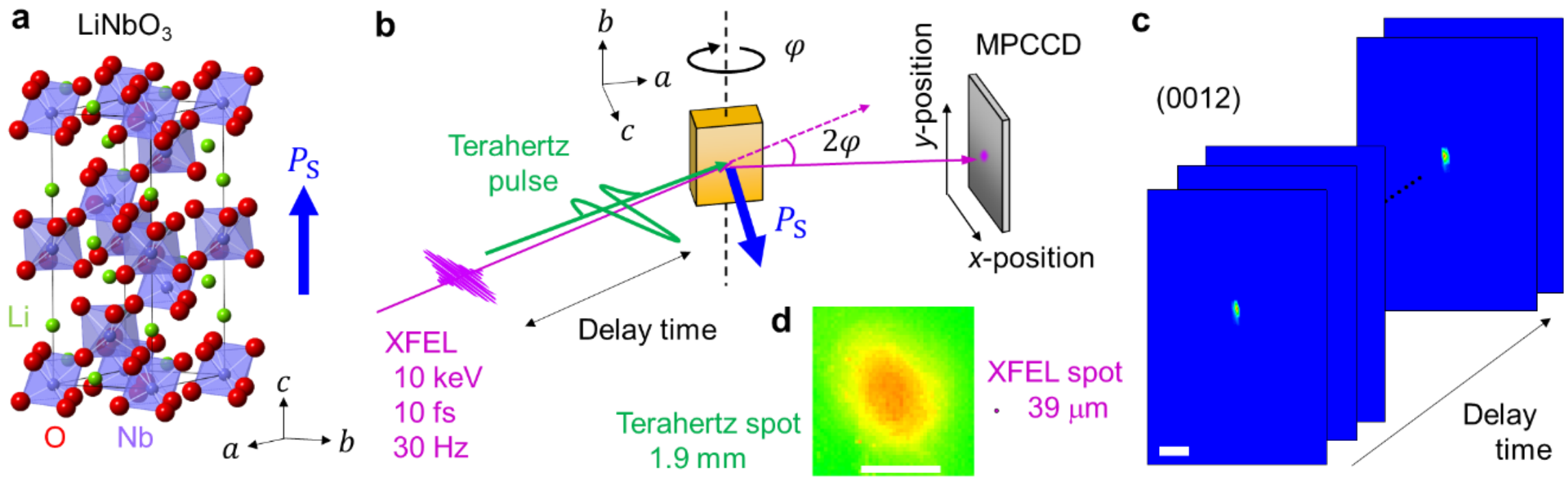

**Figure 1. Terahertz pump–X-ray diffraction probe experiments on $LiNbO_3$: Experimental setup.** (a) Crystal structure of $LiNbO_3$ with spontaneous polarization $P_S$ along the *c*-axis. (b) Schematic of the experimental setup and crystallographic configuration of the *z*-cut $LiNbO_3$ crystal, showing the sample rotation angle $\varphi$. The incident *p*-polarized terahertz pump pulses and XFEL probe pulses (10 fs, 10 keV) were collinearly focused onto the *z*-cut sample with a variable pump–probe delay. The terahertz-electric-field waveform was measured by electro-optic sampling at the sample position. (c) Two-dimensional diffraction images of the (0012) Bragg reflection were recorded as a function of the pump-probe delay on a shot-by-shot basis using a multiport charge-coupled device (MPCCD) detector (scale bar, 10 pixels). (d) Spatial profiles of the focused XFEL and terahertz beams. The XFEL beam was focused to a spot size of 39 μm, while the terahertz beam was focused to a spot size of 1.9 mm (scale bar, 1.9 mm), ensuring nearly uniform terahertz excitation over the X-ray-probed region.

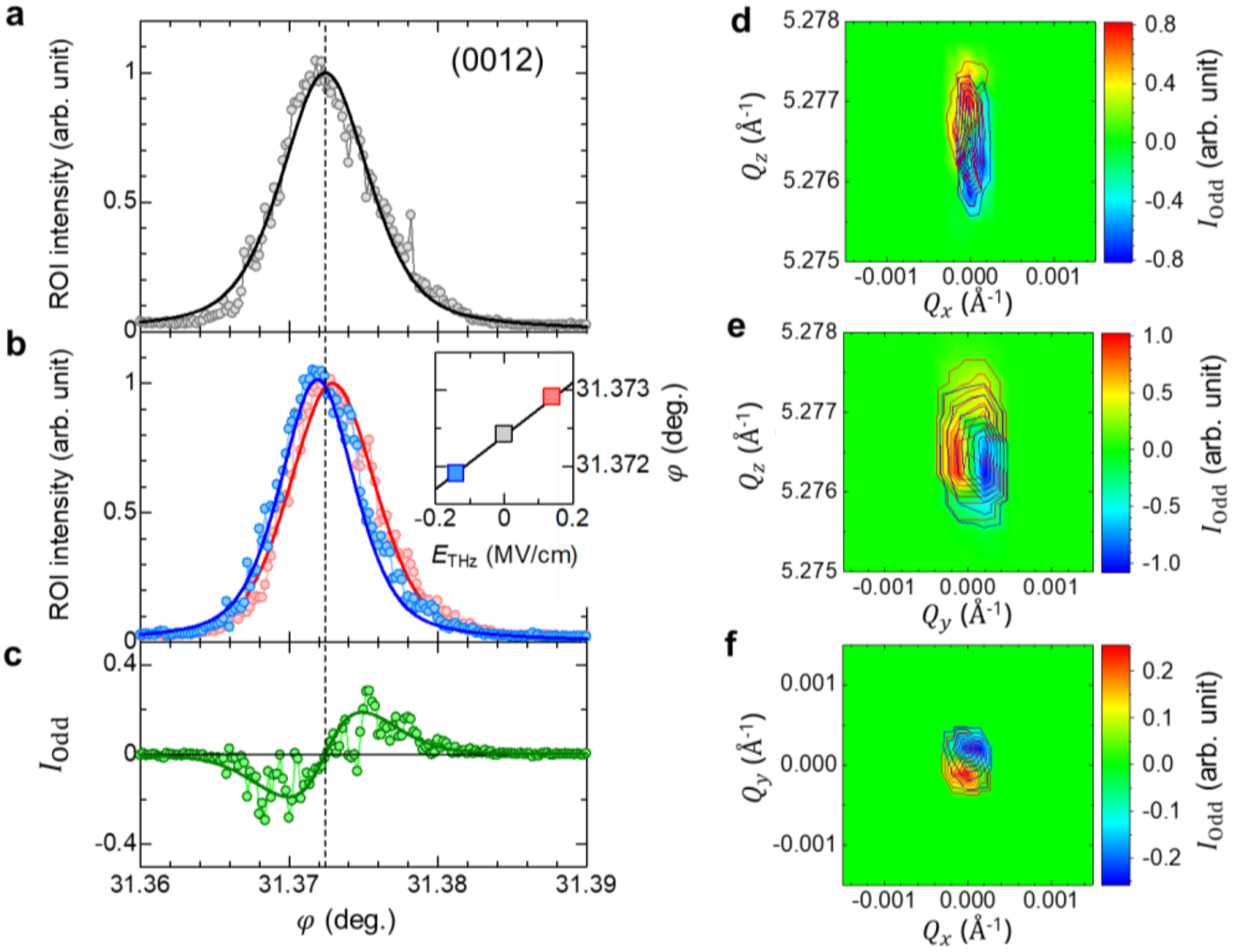

**Figure 2. Terahertz pump–X-ray diffraction probe experiments on $LiNbO_3$: Rocking curve measurements at fixed delay time.** (a) Integrated X-ray diffraction intensity within the region of interest (ROI) around the (0012) Bragg reflection as a function of the sample rotation angle $\varphi$ without terahertz excitation. The solid line represents a fit using a pseudo-Voigt function. (b) Rocking curves measured under positive and negative terahertz electric fields shown by red and blue circles, respectively. The solid lines represent fits using a pseudo-Voigt function. The inset shows the linear shift of the Bragg peak position as a function of $E_{\mathrm{THz}}$. (c) Field-odd component of the diffraction intensity $\Delta I_{\mathrm{Odd}}$. The green line represents the calculated response based on the shift of the rocking curve. (d–f) Reciprocal-space maps of $\Delta I_{\mathrm{Odd}}$ projected onto the $Q_x - Q_z$, $Q_y - Q_z$, and $Q_x - Q_y$ planes, respectively. The red and blue contours represent the projected diffraction intensity distributions measured under positive and negative terahertz electric fields, respectively.

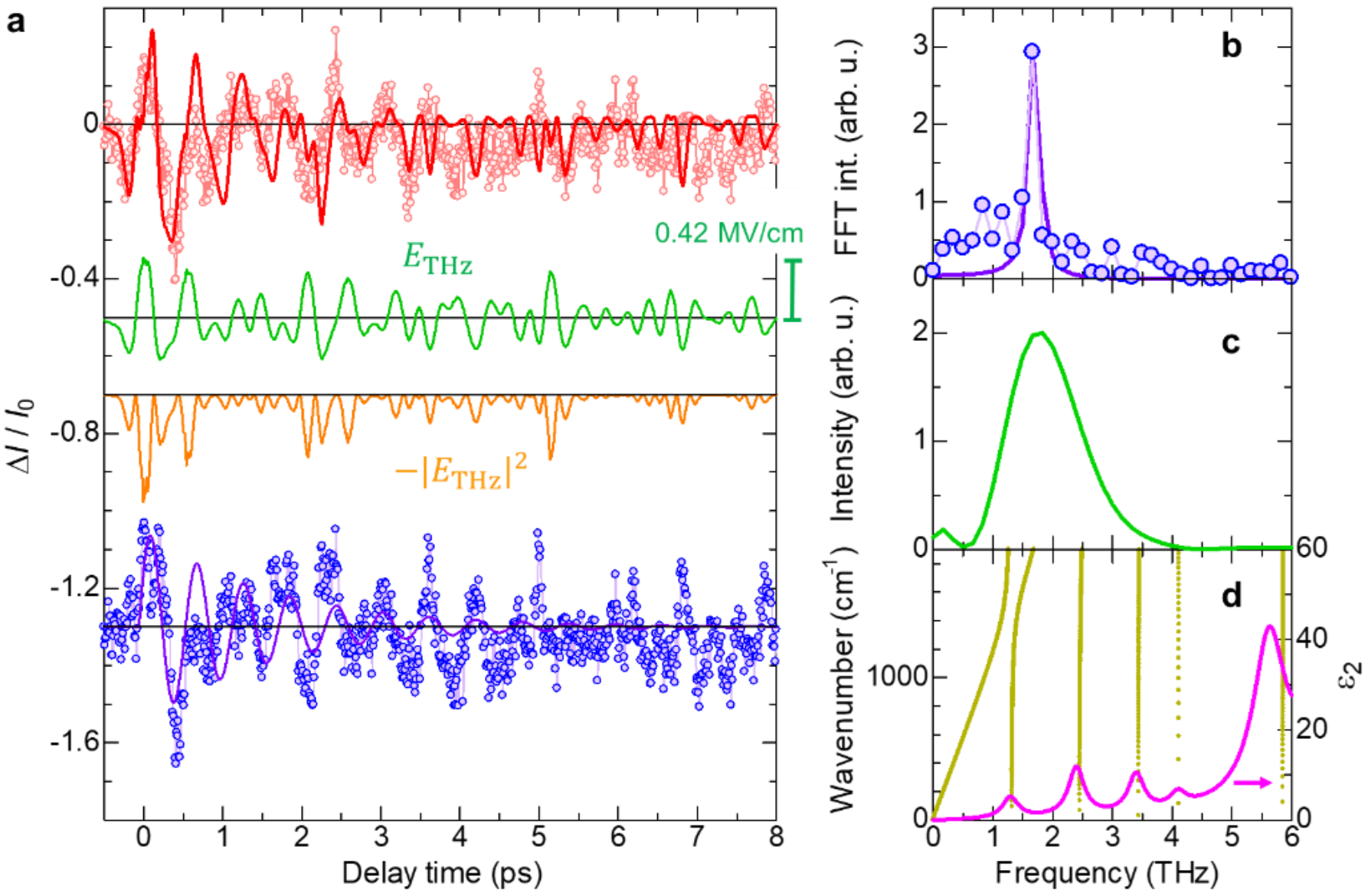

**Figure 3. Terahertz pump–X-ray diffraction probe experiments on $LiNbO_3$: Delay time measurements at fixed rocking curve.** (a) Delay-time dependence of the relative change in the integrated X-ray diffraction intensity $\Delta I/I_0$ around the (0012) Bragg reflection under terahertz excitation. The green and orange lines represent the measured terahertz-electric-field waveform $E_{\mathrm{THz}}(t)$ and it quadratic contribution $|E_{\mathrm{THz}}|^2$, respectively. The residual oscillatory component is shown by purple circles and fitted using a damped sinusoidal function with an oscillation frequency of 1.7 THz and a decay time of 1.6 ps (purple line). The red line represents the overall fit using Eq. (1). (b) Fourier intensity spectra of the residual oscillatory component (purple circles) and the fitted oscillation (purple line). (c) Fourier intensity spectrum of $E_{\mathrm{THz}}(t)$ within the temporal window encompassing the single-cycle pulse. (d) Phonon-polariton dispersion (yellow circles) calculated from the dielectric function spectra in the terahertz-to-far-infrared region (Supplementary Note 4). The imaginary part of the dielectric function $\varepsilon_2$ associated with the $A_1$ modes is also shown (pink line).

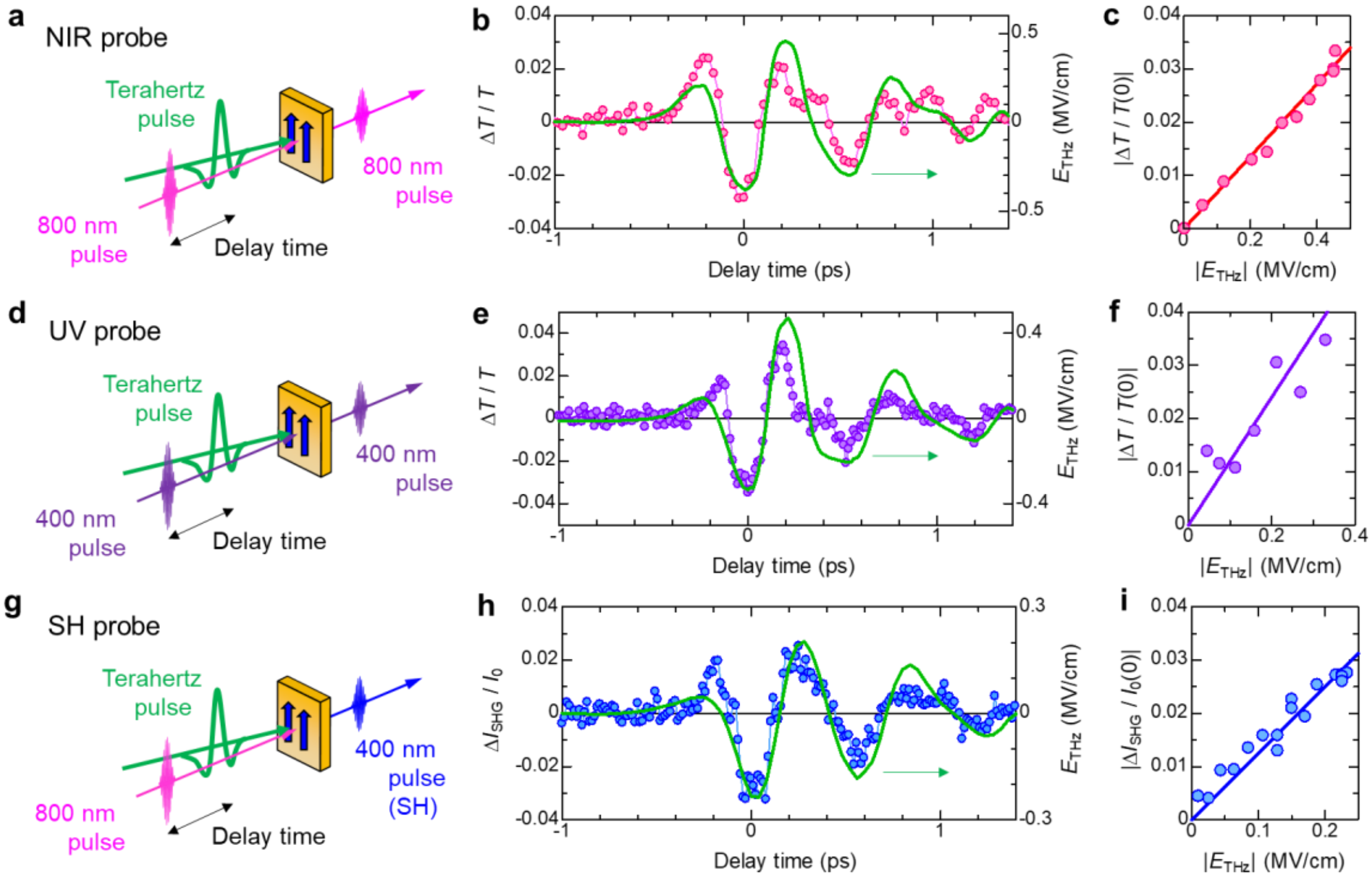

**Figure 4. Terahertz pump–near-infrared/ultraviolet optical and SH probe experiments on $LiNbO_3$.** Schematics of (a) near-infrared and (d) ultraviolet transmission measurements in the *x*-cut sample. Delay-time dependence of the relative transmission change $\Delta T/T_0$ at (b) 800 nm and (e) 400 nm under terahertz excitation, together with $E_{\mathrm{THz}}(t)$ (green lines). Dependence of $|\Delta T/T_0|$ on $|E_{\mathrm{THz}}|$ at (c) 800 nm and (f) 400 nm. The solid lines represent linear fits to the experimental data. (g) Schematic of the second-harmonic generation (SHG) measurements. (h) Delay-time dependence of the relative SH intensity change $\Delta I_{\mathrm{SH}}/I_0$ under terahertz excitation, together with the terahertz electric field waveform $E_{\mathrm{THz}}(t)$ (green line). (i) Dependence of $|\Delta I_{\mathrm{SH}}/I_0|$ on $|E_{\mathrm{THz}}|$. The solid line represents a linear fit to the experimental data.

# Supplementary Information

# Ultrafast X-ray tracking of terahertz-driven phonon-polaritons

N. Kida[1,2,*], T. Togashi[1,2], and Y. Ikemoto[1]

[1] *Japan Synchrotron Radiation Research Institute (JASRI), 1-1-1 Kouto, Sayo-cho, Hyogo 679-5198, Japan*

[2] *RIKEN SPring-8 Center, 1-1-1 Kouto, Sayo-cho, Hyogo 679-5148, Japan*

*n-kida@spring8.or.jp

## Supplementary Note 1.

## Terahertz-driven odd response in rocking curves and reciprocal-space maps

To further characterize the terahertz-driven structural deformation, we analyzed the terahertz-driven odd difference between the diffraction intensities measured under terahertz electric field $I_{\mathrm{Odd}} = I(+E_{\mathrm{THz}}) - I(-E_{\mathrm{THz}})$, in three-dimensional reciprocal space projected onto the $Q_x - Q_z$, $Q_y - Q_z$, and $Q_x - Q_y$ planes. Here, $x$, $y$, and $z$ correspond to the crystallographic *a*, *b*, and *c*-axes, respectively. In the $Q_x - Q_z$ plane, $I_{\mathrm{Odd}}$ exhibits paired positive and negative features primarily separated along $Q_z$ (Fig. 2d). The corresponding displacement is on the order of $10^{-4}$ $(1/\text{Å})$, consistent with the rocking-curve measurements (Fig. 2c). Because the (0012) reciprocal-lattice vector is directed along the *c*-axis, this longitudinal displacement reflects the terahertz-driven change in the *c*-axis lattice spacing. In the $Q_y - Q_z$ plane, the intensity features are predominantly displaced along $Q_y$ by approximately $3 \times 10^{-4}$ $(1/\text{Å})$ (Fig. 2e). This transverse displacement indicates a change in the orientation of the (0012) reciprocal-lattice vector. Using the magnitude of the (0012) reciprocal-lattice vector $Q = 5.276$ $(1/\text{Å})$, the angular difference between $+E_{\mathrm{THz}}$ and $-E_{\mathrm{THz}}$ configurations is estimated as $\Delta Q_y/Q \approx 5.276 \times 10^{-4} \sim 5.7 \times 10^{-5}\ (\mathrm{rad}) \cong 0.0033°$. Assuming a symmetric response about the zero-field configuration, the lattice tilt induced by either terahertz-electric-field polarity is approximately $0.0016°$. The $Q_x - Q_y$ projection further reveals a diagonal separation (Fig. 2e), indicating that the transverse displacement contains both $Q_x$ and $Q_y$ components. Thus, the terahertz-driven tilt is not confined to a single crystallographic direction. In the experimental geometry, the *c*-axis of the *z*-cut $LiNbO_3$ crystal is normal to the sample surface (Fig. 1b). The obliquely incident *p*-polarized terahertz electric field contains an out-of-plane component along the *c*-axis and an in-plane component along the *a*-axis. Although this geometry allows both longitudinal and transverse lattice responses, the observed $Q_y$ displacement, perpendicular to the in-plane terahertz electric field, suggests that the deformation cannot be described solely by a displacement along the applied terahertz electric field.

## Supplementary Note 2.

## Terahertz-driven even response in rocking curves and reciprocal-space maps

In the main text and Supplementary Note 1, we focused on the structural response that is odd with respect to $E_{\mathrm{THz}}$. However, the present experiments also revealed a terahertz-driven-even response that is independent of the terahertz-electric-field polarity. Here, we characterize this response through rocking-curve measurements and reciprocal-space mapping and discuss its possible origin. Supplementary Fig. S1a shows the $\varphi$ dependence of the terahertz-driven even diffraction intensity difference, defined as $I_{\mathrm{Even}} = I(+E_{\mathrm{THz}}) + I(-E_{\mathrm{THz}}) - 2I(0)$. Here, $I(0)$ is the diffraction intensity in zero terahertz electric field (Fig. 2a). The $I_{\mathrm{Even}}$ exhibits considerable scatter owing to multiple satellite peaks associated with the periodically inverted domain (PID) grating mentioned in main text: Previous high-resolution X-ray diffraction measurements of $LiNbO_3$ single crystals have revealed satellite peaks associated with PDI gratings, particularly around the (006) reflection [S1]. These satellite features become weaker for the higher-order (0012) reflection and disappear for the (0018) reflection. The weak satellite peaks observed in our (0012) rocking curve are therefore likely associated with similar PDI structures. Although there is a scatter due to PDI gratings, the magnitude of $I_{\mathrm{Even}}$ is comparable in that of $I_{\mathrm{Odd}}$ (Fig. 2c). The blue curve in the Supplementary Fig. S1a represents the calculated contribution from symmetric shifts of the rocking-curve peak position under opposite terahertz-electric-field polarities, which is proportional to the second derivative of the rocking curve, $(\Delta\varphi_0)^2 \frac{d^2 I}{d\varphi^2}$. This contribution fails to reproduce the experimental results. In contrast, the orange curve, which incorporates changes in peak intensity (from 1 to 1.08) and a narrowing of the rocking-curve width (from $0.007°$ to $0.006°$), provides a reasonable description of the measured response. These results demonstrate that the terahertz-driven even response cannot be explained solely by the second-order contribution from a peak-position shift but involves changes in both peak intensity and width.

$LiNbO_3$ is a ferroelectric, in which local variations in lattice orientation and residual strain may contribute to the rocking-curve width. Assuming independent Gaussian broadening contributions, the observed width can be approximated as

$$\Delta\omega^2 = \Delta\omega_{\text{Darwin}}^2 + \Delta\omega_{\text{Mosaic}}^2 + \Delta\omega_{\text{Strain}}^2, \tag{S1}$$

where the three terms represent the Darwin width, mosaic broadening, and strain-induced broadening, respectively. The reported $\Delta\omega_{\text{Darwin}}$ of $LiNbO_3$ is approximately 1.7 arcsec (0.000472°) [S1], substantially smaller than the observed rocking-curve width. Thus, the measured broadening is likely dominated by distributions of local lattice orientations and strains. Terahertz-driven polarization changes can modify these distributions through polarization-lattice coupling. A transient reduction in the angular distribution of locally mis-oriented regions could simultaneously narrow the rocking curve and increase its peak intensity, providing a possible explanation for the observed terahertz-driven even response.

To further examine the spatial characteristics of this response, we analyzed the three-dimensional reciprocal-space maps. Supplementary Figs. S1b–d show the $I_{\text{Even}}$ projected onto the $Q_x - Q_z$, $Q_y - Q_z$, and $Q_x - Q_y$ planes, respectively. The zero-field, positive-field, and negative-field intensity distributions are superimposed as black, red, and blue contours, respectively. Similar to the terahertz-driven odd response (Figs. 2d–2f), paired positive and negative intensity features appear near the Bragg peak with variations along $Q_z$ in the $Q_x - Q_z$ projection (Supplementary Figs. S1b) and along $Q_y$ in the $Q_y - Q_z$ projection (Supplementary Fig. S1c). A distinct $I_{\mathrm{Even}}$ responses emerge in the $Q_x - Q_y$ plane (Supplementary Fig. S1d). Whereas the terahertz-driven odd intensity features are separated along an oblique direction (Fig. 2f), the terahertz-driven even features are predominantly separated along $Q_x$, indicating a pronounced anisotropy in the structural response.

The characteristic reciprocal-space displacement along $Q_x$ is estimated to be approximately $3 \times 10^{-4}$ (1/Å). Using $Q = 5.276$ (1/Å), this displacement corresponds to an angular scale of approximately 0.0033°. If the displacement represents the full separation between two symmetrically distributed orientations, the corresponding angular deviation is approximately 0.0016°, comparable in magnitude to the terahertz-driven odd lattice tilt of 0.0016°. However, because the terahertz-driven even response cannot be described by a simple peak-position shift, this angular scale should not be interpreted as a uniform lattice tilt but rather as a characteristic measure of changes in the local lattice-orientation distribution.

Taken together, the reciprocal-space maps reveal distinct characteristics of the terahertz-driven odd and even structural responses. The terahertz-driven odd response reflects longitudinal lattice deformation along the *c*-axis accompanied by an oblique lattice tilt, whereas the terahertz-driven even response exhibits a pronounced anisotropic redistribution of diffraction intensity, predominantly along the in-plane $Q_x$ direction. This behavior is consistent with the increase in peak intensity and narrowing of the rocking curve, suggesting that strong terahertz excitation transiently modifies the distribution of local lattice orientations and strains.

## Supplementary Note 3.

## Terahertz-electric-field polarity dependence of the 1.7 THz coherent oscillation

Supplementary Fig. S2b shows the temporal evolution of $\Delta I/I_0$ measured with the reversed terahertz-electric-field polarity, together with $E_{\mathrm{THz}}(t)$ (green line) measured at sample position and $E_{\mathrm{THz}}^2(t)$ (orange line). For comparison, we also show in Supplementary Fig. S2a the expanded view of $\Delta I/I_0$ under the positive terahertz electric field shown in Fig. 2a. Characteristic oscillatory features are also observed under the negative terahertz electric field (Supplementary Fig. S2b). The purple curve represents the calculated response with the signs of $E_{\mathrm{THz}}(t)$ and 1.7 THz oscillatory components reversed while retaining the sign of $E_{\mathrm{THz}}^2(t)$. The calculated curve reasonably reproduces the temporal response under the negative terahertz electric field, including the 1.7 THz oscillation, although deviations remain in the initial response immediately following terahertz excitation. The green, orange, and purple curves represent the sign-reversed linear component, the unchanged quadratic component, and the sign-reversed 1.7 THz oscillatory component, respectively, used in the fitting.

## Supplementary Note 4.

## Estimation of complex dielectric constants based on reflectivity measurements and phonon polariton dispersion

We measured the polarized terahertz-to-far-infrared reflectivity spectrum of $LiNbO_3$ along the *c*-axis as shown in Supplementary Figs. S3a. The real $\varepsilon_1$ and imaginary $\varepsilon_2$ parts of the complex dielectric function, obtained from Kramers-Kronig analysis of the reflectivity spectrum, are shown in Supplementary Figs. 3b and 3c, respectively. The reflectivity spectrum exhibits a pronounced high-reflectivity region near 10 THz, characteristic of the Reststrahlen band associated with polar optical phonons. Strong phonon absorption occurs around 6–7 THz, accompanied by a large dielectric dispersion in which $\varepsilon_1$ changes rapidly from positive to negative values above approximately 7 THz (Supplementary Fig. S3b). Consequently, the reflectivity remains high over approximately 8–11 THz before decreasing sharply near 12 THz. The $\varepsilon_2$ spectrum exhibits several resonant absorption peaks, accompanied by corresponding dispersive features in the $\varepsilon_1$ spectrum. Two prominent $A_1$ phonon modes are identified at 6.92 THz and 7.4 THz, in good agreement with previously reported frequencies [S2, S3]. An additional distinct peak is observed at 5.63 THz. To evaluate the contributions of lower-frequency phonon modes, we fitted the dielectric function

$$\varepsilon_1(\omega) = \varepsilon_\infty + \sum_i \frac{\Delta\varepsilon_i \omega_{\mathrm{TO}}^2 (\omega_{\mathrm{TO}}^2 - \omega^2)}{(\omega_{\mathrm{TO}}^2 - \omega^2)^2 + 4\gamma_i^2 \omega^2}, \tag{S2}$$

$$\varepsilon_2(\omega) = \sum_i \frac{\Delta\varepsilon_i \omega_{\mathrm{TO}}^2 2\gamma\omega}{(\omega_{\mathrm{TO}}^2 - \omega^2)^2 + 4\gamma_i^2 \omega^2}, \tag{S3}$$

using the reported parameters of the $A_1$ modes at 1.3 THz, 2.4 THz, and 3.4 THz obtained from pump–probe spectroscopy [S4-S8]. The fitting curves are shown as green lines, and the resulting phonon parameters are summarized in Supplementary Table S1. The high-frequency dielectric constant $\varepsilon_\infty$ was set to 7 in the calculation.

The phonon-polariton dispersion relation was then calculated using the following relation:

$$k = \frac{2\pi f}{c}\sqrt{\frac{\sqrt{\varepsilon_1^2 + \varepsilon_2^2} + \varepsilon_1}{2}}. \tag{S4}$$

Here, $k$ is wavevector. The calculated phonon-polarition dispersion is shown in Fig. 3d.

**Table S1. Fitting parameters for absorptions in the terahertz-to-far-infrared region.**

| Oscillators No. | $\omega_i$ (THz) | $\Delta\varepsilon_i$ | $\gamma_i$ (THz) |
| ---: | ---: | ---: | ---: |
| 1 | 1.3 | 1.13 | 1.0 |
| 2 | 2.4 | 1.42 | 1.0 |
| 3 | 3.4 | 0.79 | 1.0 |
| 4 | 4.1 | 0.25 | 1.0 |
| 5 | 5.63 | 4.00 | 2.0 |
| 6 | 6.92 | 6.00 | 2.5 |
| 7 | 7.4 | 8.00 | 2.0 |

## Supplementary Note 5.

## Reciprocal-space scattering conditions of phonon-polariton

To evaluate the contribution of finite-wavevector phonon-polaritons to the time-resolved X-ray diffraction signal, we consider the phonon-polariton dispersion relation and the corresponding scattering conditions. In $LiNbO_3$, optical phonons strongly couple to electromagnetic fields, forming phonon polaritons with finite frequencies and wavevectors [S2, S3]. In near-infrared pump–probe measurements, the observed phonon-polariton modes are determined by the phase-matching conditions associated with optical excitation and detection [S4-S8]. Differences between the ordinary and extraordinary refractive indices can lead to the preferential detection of forward- and backward-propagating phonon polaritons. Previous terahertz pump–800-nm probe measurements of $LiNbO_3$ demonstrated broadband phonon-polariton excitation, while the probe wavevector-selection conditions favored the detection of a mode at approximately 3.9 THz [S9]. In X-ray diffraction presented here, the corresponding wavevector selection is governed by momentum conservation rather than optical birefringence. Scattering from a lattice modulation with phonon-polariton wavevector $\mathbf{k}_{\mathrm{PP}}$ can occur at $\mathbf{Q} = \mathbf{G}_{(0012)} \pm \mathbf{k}_{\mathrm{PP}}$, where $\mathbf{Q} = \mathbf{k}_{\mathrm{out}} - \mathbf{k}_{\mathrm{in}}$ is the X-ray scattering vector. For the (0012) reflection, $\mathbf{G}_{(0012)} = (0,0,G_{(0012)})$ and $\mathbf{k}_{\mathrm{PP}} = (k_x, k_y, k_z)$. The resulting scattering contributions are displaced from the Bragg reflection by $\Delta\mathbf{Q} = \pm\mathbf{k}_{\mathrm{PP}}$.

To determine the phonon-polariton dispersion relation, we measured the polarized terahertz-to-far-infrared reflectivity spectrum of $LiNbO_3$ along the *c*-axis (Supplementary Note 4 and Supplementary Fig. S3) from which the phonon-polariton dispersion relation was calculated (Fig. 3d). At 1.7 THz, the estimated phonon-polariton wavevector magnitude is $1.5 \times 10^3\ \mathrm{cm}^{-1}$. In the experimental geometry, the incident terahertz pulse propagates at approximately 58.6° relative to the *c*-axis. Assuming that the excited phonon-polariton propagates along this direction, the wavevector components are $k_x \approx 1.28 \times 10^3\ \mathrm{cm}^{-1}$ and $k_z \approx 0.78 \times 10^3\ \mathrm{cm}^{-1}$. The corresponding reciprocal-space displacements are $\Delta Q_x = \pm 1.28 \times 10^{-5}\ \mathrm{Å}^{-1}$, $\Delta Q_y \approx 0$, and $\Delta Q_z = \pm 0.78 \times 10^{-5}\ \mathrm{Å}^{-1}$. These displacements are smaller than the experimentally observed width of the (0012) Bragg peak (Figs. 2a and 2b). Consequently, separate phonon-polariton satellite peaks cannot be resolved under the present experimental conditions. Nevertheless, finite-wavevector lattice modulations may contribute to the measured diffraction signal through changes in the Bragg peak intensity, position, or profile. Thus, the absence of resolved satellite peaks does not exclude a contribution from finite-wavevector phonon polaritons to the observed coherent diffraction dynamics.

## Supplementary Note 6.

## Terahertz-driven optical transmission change

To investigate terahertz-driven electro-optic response through the refractive-index change, we performed ultrafast time-resolved transmission measurements using 800-nm near-infrared and 400-nm ultraviolet probe pulses, both within the transparent spectral region of $LiNbO_3$, as illustrated in Figs. 4a and 4d, respectively. The sample was the *x*-cut $LiNbO_3$. Figure 4b shows the temporal evolution of the relative 800-nm transmission change $\Delta T/T_0$, together with $E_{\mathrm{THz}}(t)$. The observed $\Delta T/T_0$ closely follows the $E_{\mathrm{THz}}(t)$, reaching a maximum −3% at −0.4 MV/cm and $|\Delta T/T_0|$ linearly increases with $|E_{\mathrm{THz}}|$ (Fig. 4c). Furthermore, reversing the polarity of $E_{\mathrm{THz}}(t)$ reverses the temporal profile of $\Delta T/T_0$ (Supplementary Note 7).

A similar response is observed for the 400-nm probe pulses (Fig. 4d), as evidenced by the temporal evolution of $\Delta T/T_0$ with −3.5% at −0.3 MV/cm (Fig. 4e) and exhibiting a linear dependence on $E_{\mathrm{THz}}$ dependence (Fig. 4f). These results demonstrate that the transmission modulation at both probe wavelengths is predominantly linear in the terahertz electric field.

Because both probe wavelengths lie within the transparent region of $LiNbO_3$, we attribute the observed $\Delta T/T_0$ primarily to terahertz-induced refractive-index changes $\Delta n/n_0$. Neglecting multiple internal reflections and optical absorption, the total Fresnel transmission through the air/$LiNbO_3$ and $LiNbO_3$/air interfaces is expressed as $T_0 = \frac{16n^2}{(1+n)^4}$, where $n$ is the refractive index at the respective probe wavelength for light polarized along the *c*-axis. For a small refractive-index change $\Delta n$, the relative transmission change is given by $\frac{\Delta T}{T_0} = -2\frac{n-1}{n+1}\frac{\Delta n}{n_0}$. Using the refractive indices of 2.1755 and 2.3321 at 800 and 400 nm, respectively, calculated from the Sellmeier equation [S10], $\Delta T/T_0$ of −3% and −3.5% correspond to $\Delta n/n_0$ of approximately −4.05% and −4.34%, respectively

## Supplementary Note 7.

## Terahertz-electric-field polarity dependence of the transmission change at 800 nm

Supplementary Fig. S4 shows the temporal evolution of the transmission change $\Delta T/T_0$ at 800 nm, measured for opposite polarities of the terahertz electric field. The data shown by pink circles are identical to those shown in Fig. 4b. The solid lines represent the terahertz-electric-field waveform, measured at the sample position. Reversing the polarity of the terahertz electric field reverses the sign of $\Delta T/T_0$ while preserving its temporal profile. This polarity dependence further confirms that the observed transmission change originates predominantly from the change of the refractive index and/or linear electro-optic effect.

## Supplementary Note 8.

## Comparison of effective electro-optic coefficients with the Sellmeier relation

Supplementary Fig. S5a shows the wavelength dependence of the extraordinary refractive index spectrum of $LiNbO_3$ along the *c*-axis in the transparent spectral region, calculated using the reported Sellmeier equation [S10]. The refractive indices of 2.1755 and 2.3321 at 800 nm and 400 nm, respectively, were used to estimate the refractive-index changes and effective electro-optic coefficients in the main text.

Supplementary Fig. S5b shows the effective electro-optic coefficients $r_{33}(\Omega_{\mathrm{THz}}, 800\ \mathrm{nm})$ and $r_{33}(\Omega_{\mathrm{THz}}, 400\ \mathrm{nm})$ estimated from the present terahertz

pump–optical probe transmission measurements (red circles). The blue circle represents the reported value of $r_{33}(0, 632.8\ \mathrm{nm})$ in congruent $LiNbO_3$ [S11], while the arrow indicates the reported values of $r_{33}(0.27\ \mathrm{THz}, 0.27\ \mathrm{THz})$ in $LiNbO_3$ thin films [S12]. The solid line represents the wavelength dependence of $r_{33}(0, \lambda)$ described by the reported Sellmeier-type equation for congruent $LiNbO_3$ over a wide wavelength range from 409 to 3390 nm [S13]. Although the observed effective electro-optic coefficient increases toward shorter probe wavelengths, consistent with the reported wavelength dispersion, its magnitude substantially exceeds the values expected from the Sellmeier-type equation.

## Supplementary Note 9.

## Terahertz-driven second-harmonic intensity modulation

To investigate terahertz-driven nonlinear optical response, we performed ultrafast time-resolved second-harmonic generation (SHG) measurements using 800-nm near-infrared probe pulses, as illustrated in Fig. 4g. The sample was the same *x*-cut $LiNbO_3$ also used in the optical transmission measurements. To confirm that the detected 400-nm signal originates from SHG, we measured its dependence on the incident 800-nm probe laser power. As shown in Supplementary Fig. S6, the SH intensity scales quadratically with the incident probe laser power, as expected for a second-order nonlinear optical process.

To clarify the origin of the terahertz-driven SH intensity change $\Delta I_{\mathrm{SH}}/I_0$, we measured its dependence on the polarization angle of the incident terahertz electric field. Here, $\theta$ denotes the angle between the terahertz electric field and the *c*-axis, with $\theta = 0°$ corresponding to $E_{\mathrm{THz}}||c$. As shown in Supplementary Fig. S7, $\Delta I_{\mathrm{SH}}/I_0$ at 0 ps, $\Delta I_{\mathrm{SH}}/I_0(0)$, reaches its maximum at $\theta = 0°$, vanishes at $\theta = 90°$, and reverses sign at

$\theta = 180°$.

$LiNbO_3$ belongs to the crystallographic point group $3m$, for which the nonzero components of the second-order nonlinear optical susceptibility tensor are given by $\chi_{zzz}, \chi_{zxx} = \chi_{zyy}, \chi_{xxz} = \chi_{xzx} = \chi_{yyz} = \chi_{yzy}, \chi_{yyy} = -\chi_{yxx} = -\chi_{xyx} = -\chi_{xxy}$ [S14, S15]. The corresponding contracted tensor contains four independent coefficients, $d_{33}$, $d_{31}$, $d_{15}$, and $d_{22}$. The second-order nonlinear polarization induced by an optical electric field $\mathbf{E} = (E_x, E_y, E_z)$ can be expressed as

$$\mathbf{P}^{(2)} = \begin{bmatrix} P_x \\ P_y \\ P_z \end{bmatrix} = 2\varepsilon_0 \begin{bmatrix} 0 & 0 & 0 & 0 & d_{15} & -d_{22} \\ -d_{22} & d_{22} & 0 & d_{15} & 0 & 0 \\ d_{31} & d_{31} & d_{33} & 0 & 0 & 0 \end{bmatrix} \begin{bmatrix} E_x^2 \\ E_y^2 \\ E_z^2 \\ 2E_yE_z \\ 2E_zE_x \\ 2E_xE_y \end{bmatrix}. \tag{S5}$$

In the present experiment, the polarization of the 800-nm probe pulses was fixed parallel to the *c*-axis (the *z*-axis). Thus, the incident optical electric field is given by $\mathbf{E} = E_0(0, 0, 1)$ and the polarization in the absence of the terahertz electric field becomes

$$\begin{bmatrix} P_x \\ P_y \\ P_z \end{bmatrix} = 2\varepsilon_0 d_{33} E_0^2 \begin{bmatrix} 0 \\ 0 \\ 1 \end{bmatrix}. \tag{S6}$$

Therefore, the unperturbed polarization has only a component along the *c*-axis.

We next consider the SH polarization change induced by $E_{\mathrm{THz}}$. Assuming a response linear in $E_{\mathrm{THz}}$, the nonlinear polarization at the second-harmonic frequency can be written as

$$\mathbf{P}_i(2\omega) = 2\varepsilon_0 \sum_{jk} d_{ijk} E_j(\omega) E_k(\omega) + 2\varepsilon_0 \sum_{jkl} g_{ijkl} E_j(\omega) E_k(\omega) E_{\mathrm{THz},l}, \tag{S7}$$

where $g_{ijkl}$ is an effective response tensor describing the terahertz-field-induced modulation of the second-order nonlinear optical polarization. For the *z*-polarized 800-nm probe pulses, the terahertz-induced change in SH polarization reduces to

$$\Delta \mathbf{P}_i(2\omega) = 2\varepsilon_0 E_0^2 \sum_l g_{izzl}\, E_{\mathrm{THz},l}. \tag{S8}$$

From the $3m$ crystal symmetry, the first-order modulation of the $z$-polarized SH component is driven only by the $z$ component of $E_{\mathrm{THz}}$. In contrast, $E_{\mathrm{THz}}$ perpendicular to the $c$-axis can induce SH polarization components transverse to the $c$-axis. For the present experimental geometry, in which $E_{\mathrm{THz}}$ is rotated within the $yz$ plane, the induced SH polarization components are

$$\Delta \mathbf{P}_z(2\omega) = 2\varepsilon_0 E_0^2 g_{zzzz} E_{\mathrm{THz}} \cos\theta, \tag{S9}$$

$$\Delta \mathbf{P}_y(2\omega) = 2\varepsilon_0 E_0^2 g_{yzzy} E_{\mathrm{THz}} \sin\theta. \tag{S10}$$

Here, $\varepsilon_0$ is the vacuum permittivity. Because the SH intensity is proportional to the squared amplitude of the nonlinear polarization, and the unperturbed SH polarization is directed exclusively along the $z$-axis, the SH intensity under terahertz excitation is given by

$$I_{\mathrm{SH}} \propto \left|\mathbf{P}^{(2)} + \Delta \mathbf{P}_z(2\omega)\right|^2 + \left|\Delta \mathbf{P}_y(2\omega)\right|^2. \tag{S11}$$

For sufficiently small terahertz-induced perturbations, the contribution from the transverse SH polarization enters only at second order in $E_{\mathrm{THz}}$. Retaining terms linear in $E_{\mathrm{THz}}$, we obtain

$$\frac{\Delta I_{\mathrm{SH}}}{I_0} \cong 2\mathrm{Re}\left(\frac{g_{zzzz}}{d_{33}}\right) E_{\mathrm{THz}} \cos\theta. \tag{S12}$$

Thus, the first-order $\Delta I_{\mathrm{SH}}/I_0$ is proportional to the component of $E_{\mathrm{THz}}$ along the $c$-axis. The solid line in Supplementary Fig. S7 represents the $\theta$ dependence calculated using Eq. (S12), which agrees well with the experimental results. These results demonstrate that the observed polarization-angle dependence is consistent with a terahertz-field-linear modulation of the nonlinear optical polarization governed by the $3m$ crystal symmetry of $LiNbO_3$.

Similar electric-field-induced modulations of SH intensity have been reported in a wide range of materials, not limited to ferroelectrics. These include liquids [S16, S17] and piezoelectrics such as $\beta$-$BaB_2O_4$ (BBO) [S18] and GaP [S19], quantum paraelectics such as $SrTiO_3$ [S20] and $KTaO_3$ [S21], and inorganic ferroelectrics such as $LiNbO_3$ [S22], $BaTiO_3$ [S23], $BiFeO_3$ [S24, S25], $BiCoO_3$ [S26], $LuFe_2O_4$ [S27]. Such modulations have also been observed in organic ferroelectrics, including bis(ethylenedithio)tetrathiafulvalene triiodide [S28], a supramolecular co-crystal ferroelectric composed of protonated 2,3-di(2-pyridinyl)pyrazine (Hdppz) and deprotonated chloranilic acid (Hca) [S29], and both the ferroelectric [S30] and paraelectric [S31] phases of TTF-CA. These responses are generally associated with electric-field-induced SHG. The SH intensity modulation observed here in $LiNbO_3$ reaches approximately 3% at 0.3 MV/cm, indicating a relatively strong nonlinear optical response.

To examine the magnitude of the observed terahertz-driven nonlinear optical response, we compare the $\Delta I_{\mathrm{SH}}/I_0$ with the expected linear dielectric response. The terahertz-driven polarization change along the *c*-axis is given by $\Delta P = \varepsilon_0(\varepsilon_{33} - 1)E_{\mathrm{THz}}$, where $\varepsilon_{33}$ is the relative dielectric constant along the *c*-axis. Using the reported values of the spontaneous polarization $P_{\mathrm{S}} = 0.7\ \mathrm{C/m^2}$ [S32] and the relative dielectric constant $\varepsilon_{33} = 30$ [S33, S34], we obtain $\Delta P/P_{\mathrm{S}} = 1.1\%$, comparable to the observed $\Delta P_{\mathrm{NL}}/P_0 = 1.5\%$. The magnitude of the SHG response is consistent with that expected from the linear dielectric response. Using the relation $I_{\mathrm{SH}} \propto |P_{\mathrm{NL}}|^2$, the relative change in nonlinear optical polarization is given by $\Delta P_{\mathrm{NL}}/P_0 = {}^1/_2\, \Delta I_{\mathrm{SH}}/I_0$. The observed 3% change in $I_{\mathrm{SH}}/I_0$ thus corresponds to a 1.5% change in $\Delta P_{\mathrm{NL}}/P_0$.

# Supplementary Note 10.

## Estimation of static elastic constant

The static electrostriction coefficient $Q_{33}$ along the *c*-axis of $LiNbO_3$ was estimated from the piezoelectric coefficient $d_{33}$ and the relative dielectric constant $\varepsilon_{33}$ [S33]. Within the linear dielectric response at low frequencies, the electric-field-induced polarization change along the *c*-axis is given by $\Delta P = \varepsilon_0(\varepsilon_{33} - 1)$. The corresponding strain induced by the converse piezoelectric effect is expressed as $\Delta S_3 = d_{33}E_3$. Using the electrostrictive relationship $\Delta S_3 \approx 2Q_{33}P_{\mathrm{S}}\Delta P$ for small polarization changes around $P_{\mathrm{S}}$, $Q_{33}$ is obtained as $Q_{33} = d_{33}/[2P_{\mathrm{S}}\varepsilon_0(\varepsilon_{33} - 1)]$. Using $d_{33} = 6$ pm/V [S33], $\varepsilon_{33} = 30$ [S33, S34], and $P_{\mathrm{S}} = 0.71\ \mathrm{C/m^2}$ [S32], we obtain $Q_{33} = 1.65 \times 10^{-2}\ \mathrm{m^4/C^2}$.

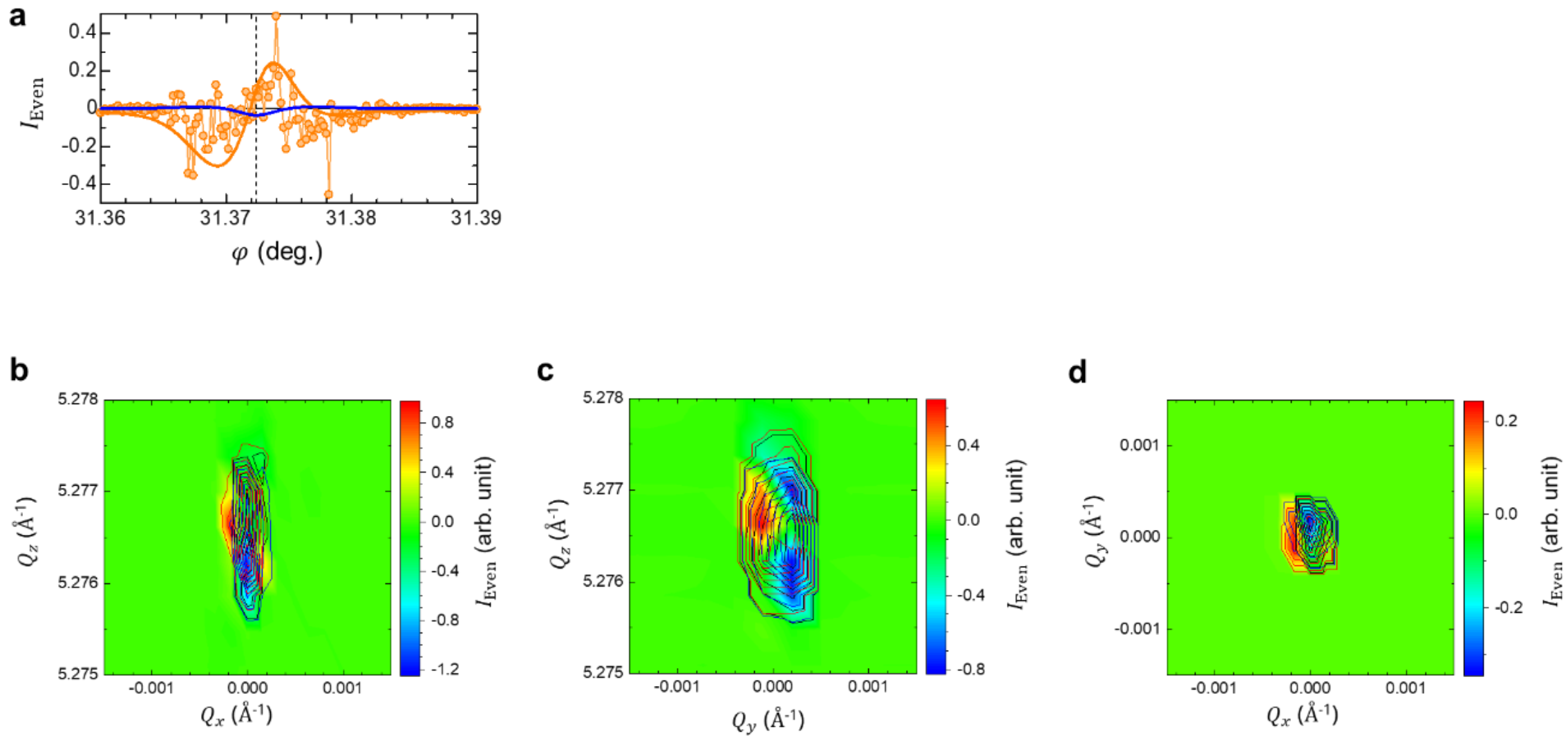

**Supplementary Figure S1. Terahertz-driven even response in rocking curves and reciprocal-space maps.** (a) Rocking curve of field-even component of the terahertz-driven diffraction intensity change $\Delta I_{\mathrm{Even}}$. (d–f) Reciprocal-space maps of $\Delta I_{\mathrm{Even}}$ projected onto the $Q_x - Q_z$, $Q_y - Q_z$, and $Q_x - Q_y$ planes, respectively. The zero-field, positive-field, and negative intensity distributions are superimposed as black, red, and blue contours, respectively.

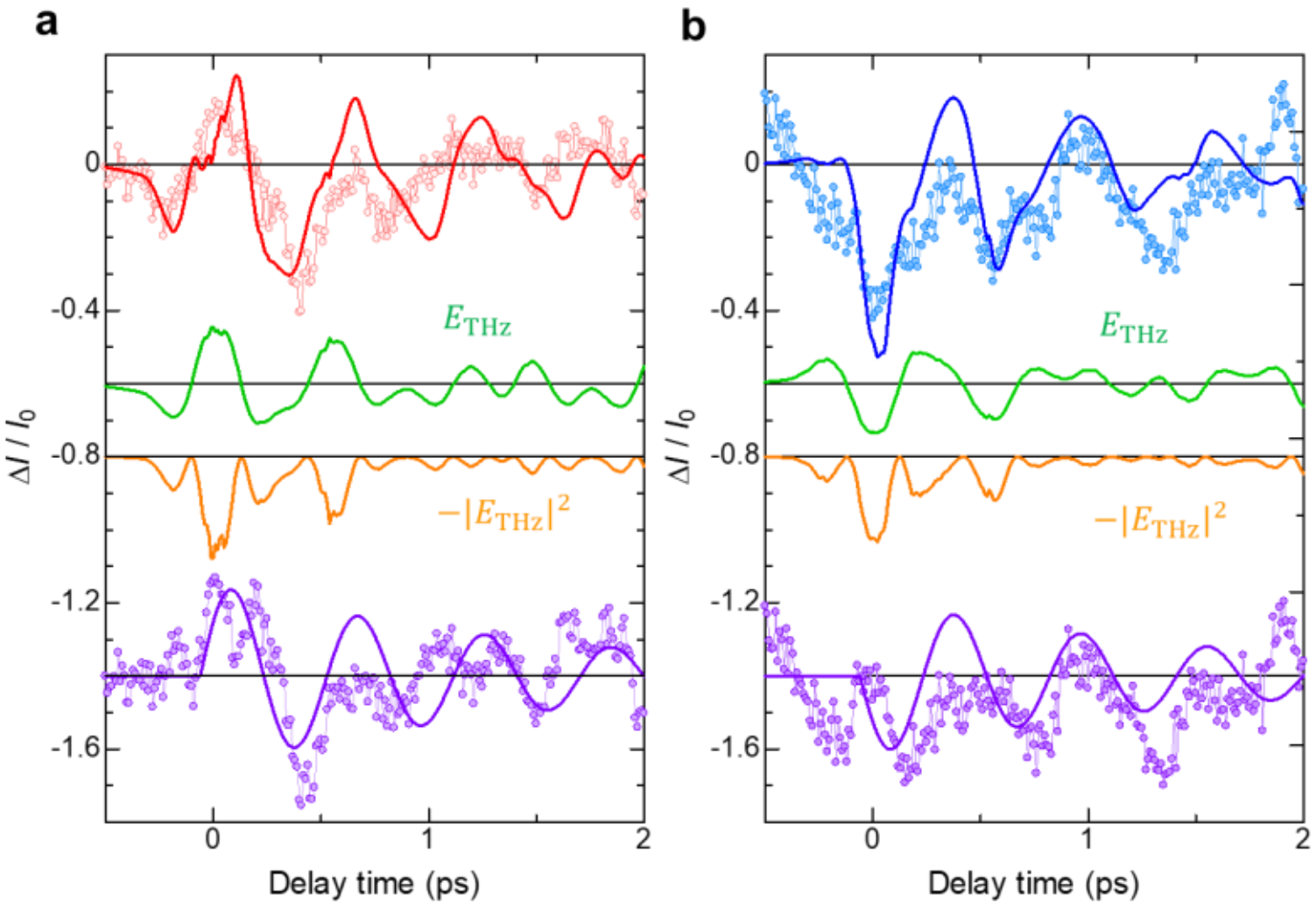

**Supplementary Figure S2. Terahertz-electric-field-polarity dependence.** Delay-time dependence of the diffracted X-ray intensity integrated over the region of interest (ROI) around the (0012) reflection under opposite terahertz-electric-field polarities; (a) positive and (b) negative terahertz excitation. The green, orange, and purple lines represent the measured terahertz-electric-field waveform, its square, and a damped oscillator model with a resonance frequency of 1.7 THz, respectively.

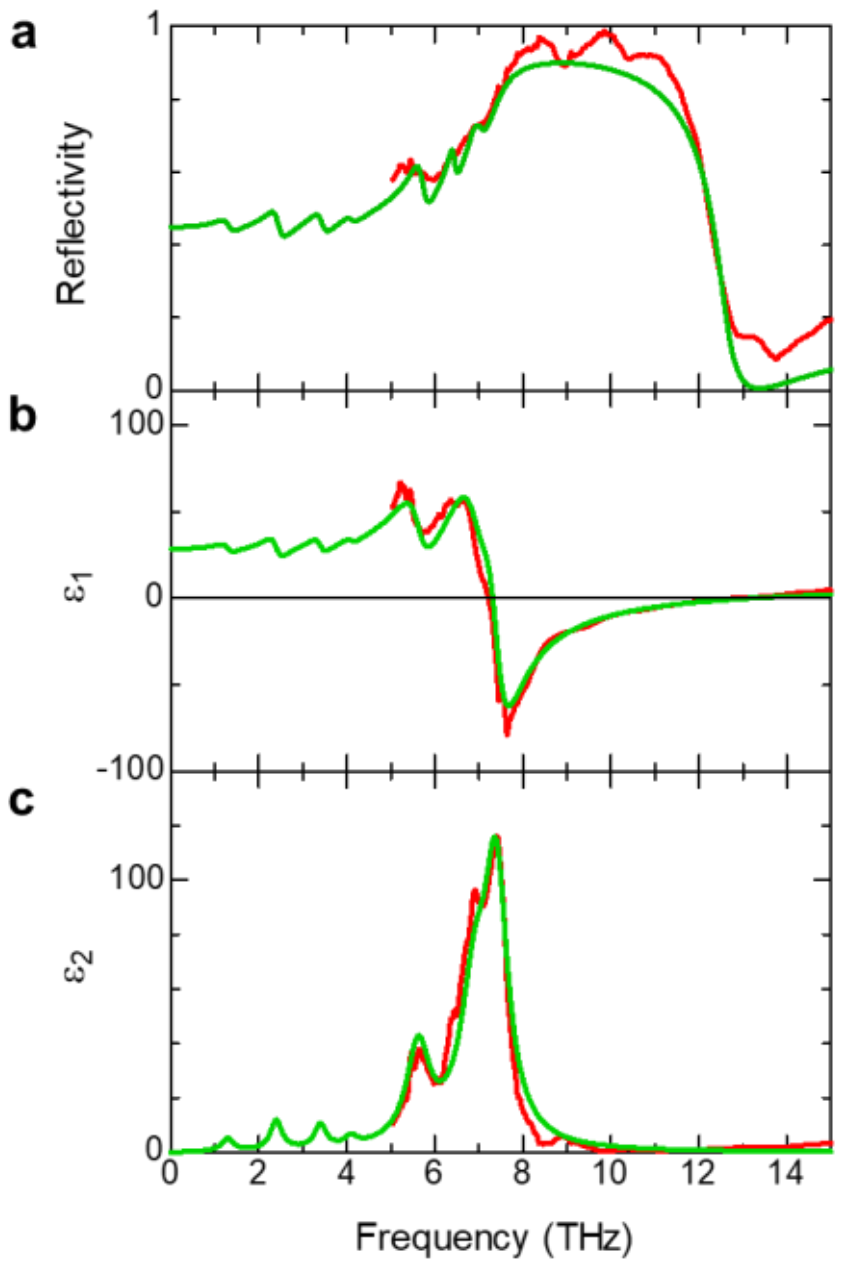

**Supplementary Figure S3. Terahertz-to-far-infrared reflectivity and complex dielectric function spectra of $LiNbO_3$.** (a) Polarized reflectivity spectrum (red line) along the *c*-axis (extraordinary axis). (b) Real and (c) imaginary parts of the complex dielectric function (red lines), $\varepsilon_1$ and $\varepsilon_2$, respectively, obtained from Kramers-Kronig analysis of the reflectivity spectrum in (a). The green lines are fitting results using Eqs. (S2) and (S3) with parameters listed in Supplementary Table S1.

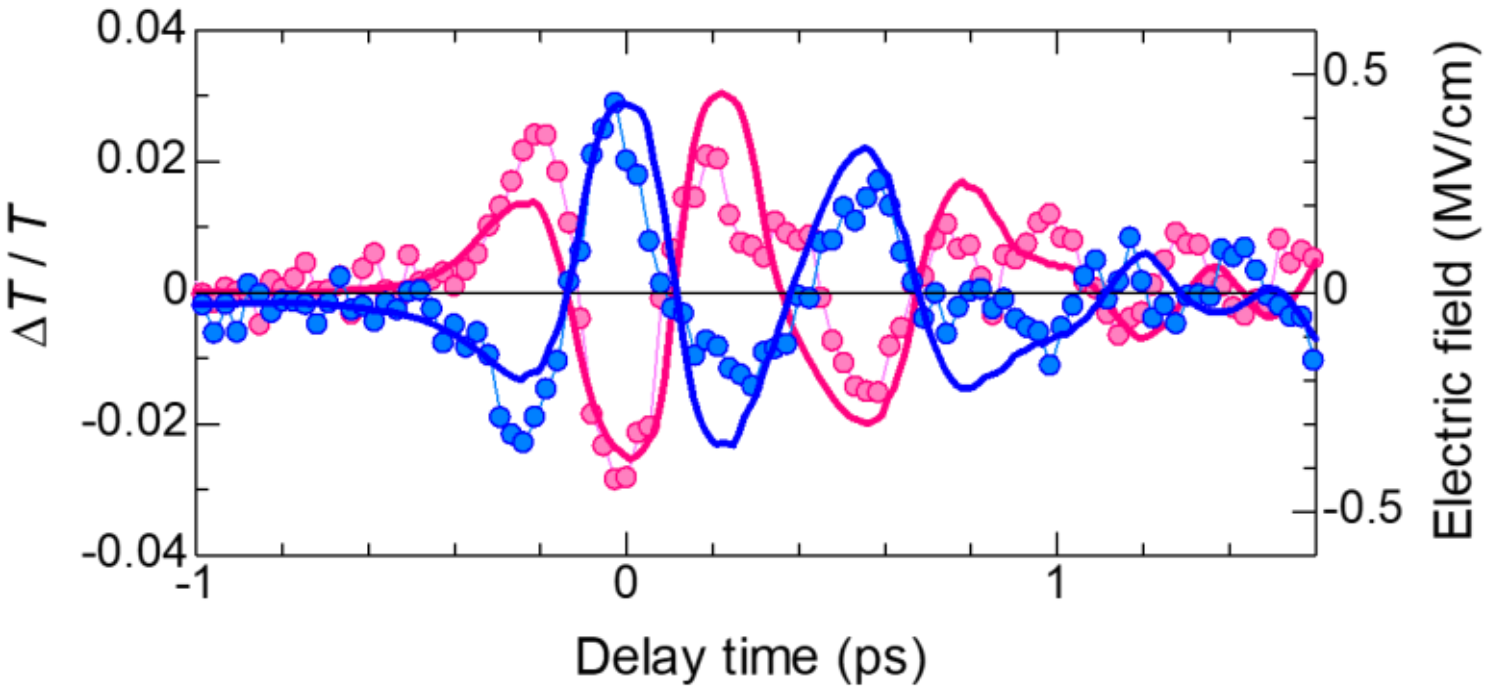

**Supplementary Figure S4. Terahertz-electric-field polarity dependence of near-infrared 800 nm transmission modulation in $LiNbO_3$.** Temporal evolution of the relative transmission change $\Delta T/T_0$ measured using 800-nm probe pulses under opposite terahertz-electric-field polarities. Reversing the terahertz-electric-field polarity (indicated by solid lines) reverses the sign of the transmission response, demonstrating its field-odd character.

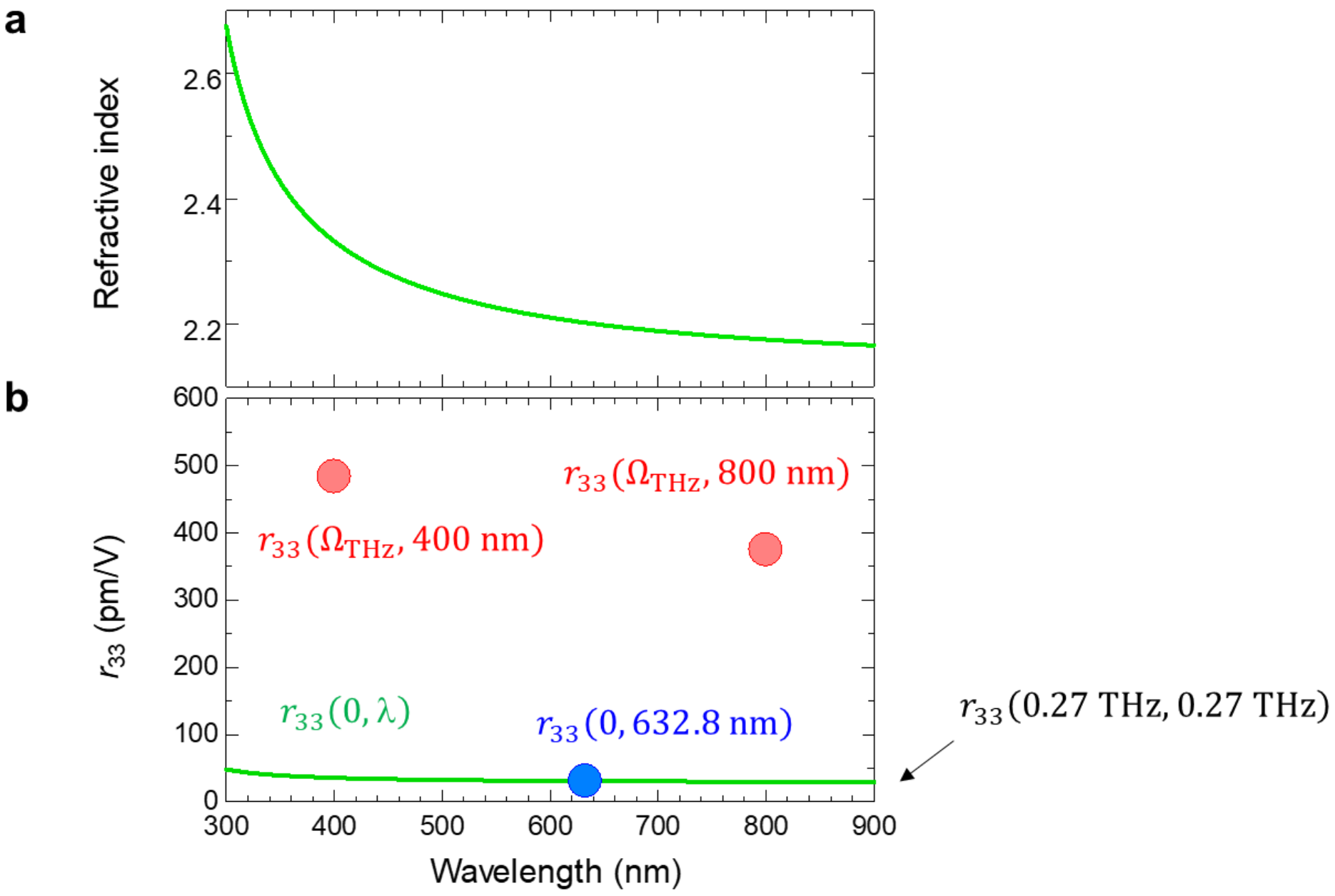

**Supplementary Figure S5. Wavelength dependences of the refractive index and electro-optic coefficient of $LiNbO_3$.** (a) Extraordinary refractive index (along the *c*-axis) calculated using the reported Sellmeier equation [S10]. (b) Effective electro-optic coefficients $r_{33}(\Omega_{\mathrm{THz}}, 800\ \mathrm{nm})$ and $r_{33}(\Omega_{\mathrm{THz}}, 400\ \mathrm{nm})$ estimated from the terahertz pump–optical probe transmission measurements at 800 nm and 400 nm (red circles). The blue circle represents the reported value $r_{33}(0, 632.8\ \mathrm{nm})$ at 632.8 nm [S11] and the arrow indicates the reported value $r_{33}(0.27\ \mathrm{THz}, 0.27\ \mathrm{THz})$ at 0.27 THz [S12]. The solid line represents the wavelength dependence of $r_{33}(0, \lambda)$ described by the reported Sellmeier-type equation for congruent $LiNbO_3$ [S13].

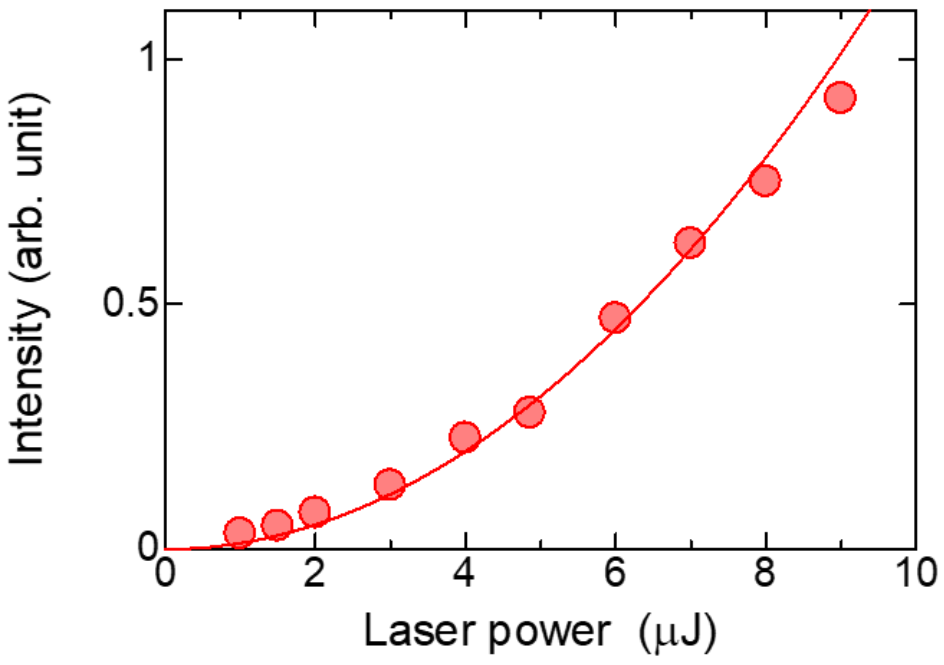

**Supplementary Figure S6. Power dependence of second-harmonic (SH) generation in $LiNbO_3$**. Intensity of the transmitted 400-nm SH signal as a function of the incident 800-nm probe laser power. The SH intensity exhibits a quadratic dependence on the incident laser power, consistent with a second-order nonlinear optical process.

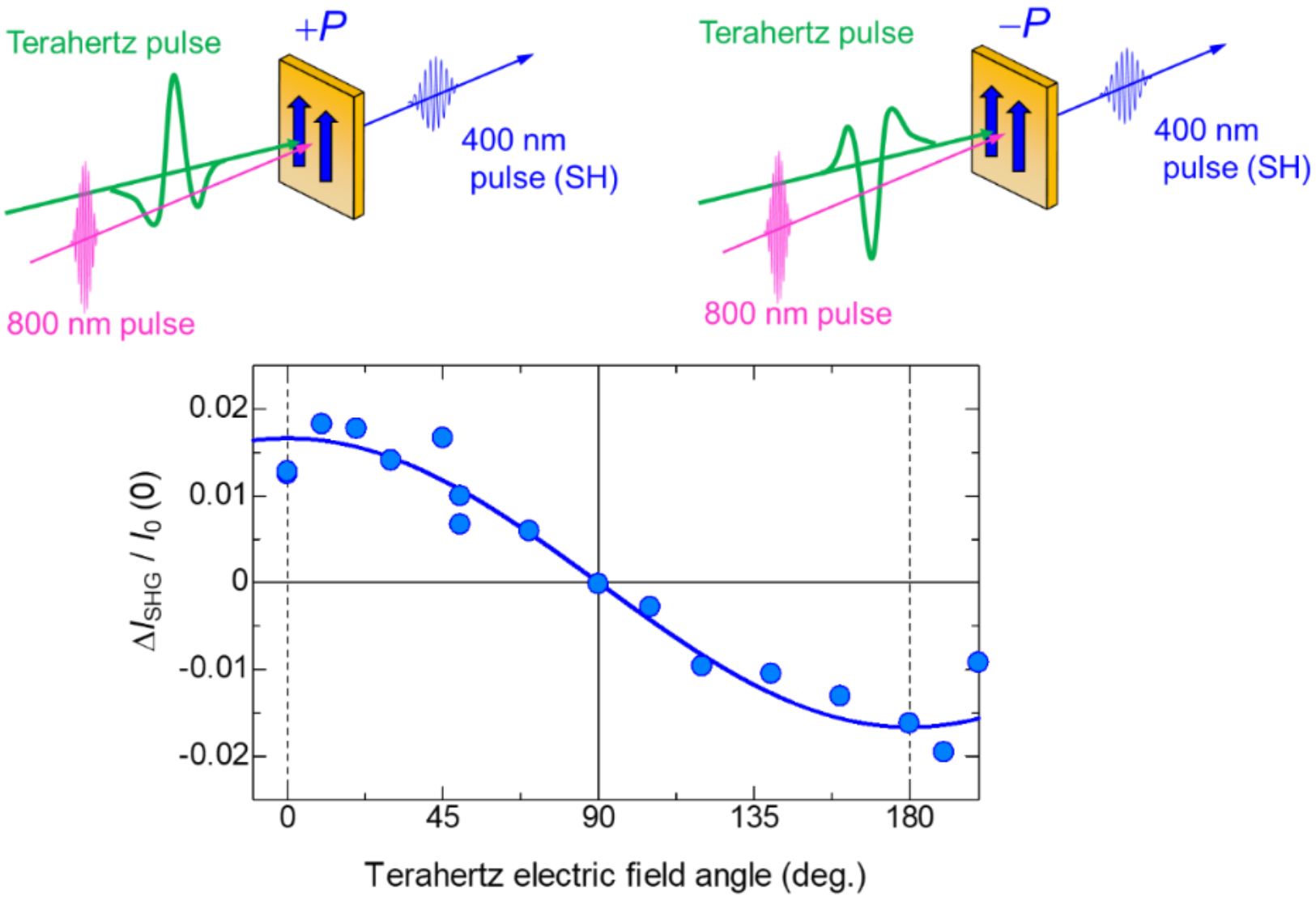

**Supplementary Figure S7. Polarization-angle dependence of terahertz-driven SH intensity modulation in $LiNbO_3$.** Relative change in SH intensity $\Delta I_{\mathrm{SH}}/I_0$ as a function of the angle $\theta$ between the terahertz electric field and the *c*-axis. $\Delta I_{\mathrm{SH}}/I_0$ is maximal at $\theta = 0°$, vanishes at $\theta = 90°$, and reverses sign at $\theta = 180°$. The solid line represents the calculated angular dependence based on the $3m$ crystal symmetry in Eq. (S12).